\documentclass[11pt, a4paper]{article}
\usepackage[a4paper, margin=2.5cm]{geometry}
\usepackage[T1]{fontenc}
\usepackage[english]{babel}
\usepackage{amsmath,amsthm}
\IfFileExists{newtxtext.sty}{\usepackage{newtxtext,newtxmath}}{\usepackage{txfonts}}
\usepackage{colortbl,tabularx}
\usepackage{xcolor}
\usepackage{booktabs}
\usepackage{float}
\newif\ifusealgpackages
\IfFileExists{algorithm.sty}{\IfFileExists{algpseudocode.sty}{\usealgpackagestrue}{}}{}
\ifusealgpackages
  \usepackage{algorithm}
  \usepackage{algpseudocode}
\else
  \floatstyle{ruled}
  \newfloat{algorithm}{htbp}{loa}
  \floatname{algorithm}{Algorithm}
  \floatstyle{plain}
  \newcounter{algline}[algorithm]
  \newlength{\algindent}
  \newenvironment{algorithmic}[1][]{\par\smallskip\setlength{\algindent}{0pt}%
     \setlength{\parindent}{0pt}\setlength{\parskip}{1.2pt}}{\par\smallskip}
  \newcommand{\State}{\par\refstepcounter{algline}\noindent
    \makebox[1.8em][r]{\footnotesize\arabic{algline}.\enspace}\hspace*{\algindent}\ignorespaces}
  \newcommand{\Statex}{\par\noindent\ignorespaces}
  \newcommand{\Require}{\Statex\textbf{Input}\quad}
  \newcommand{\Ensure}{\Statex\textbf{Output}\quad}
  \newcommand{\If}[1]{\State\textbf{if} #1 \textbf{then}\addtolength{\algindent}{1.4em}}
  \newcommand{\EndIf}{\addtolength{\algindent}{-1.4em}\State\textbf{end if}}
  \newcommand{\While}[1]{\State\textbf{while} #1 \textbf{do}\addtolength{\algindent}{1.4em}}
  \newcommand{\EndWhile}{\addtolength{\algindent}{-1.4em}\State\textbf{end while}}
  \newcommand{\For}[1]{\State\textbf{for} #1 \textbf{do}\addtolength{\algindent}{1.4em}}
  \newcommand{\EndFor}{\addtolength{\algindent}{-1.4em}\State\textbf{end for}}
  \newcommand{\Loop}{\State\textbf{loop}\addtolength{\algindent}{1.4em}}
  \newcommand{\EndLoop}{\addtolength{\algindent}{-1.4em}\State\textbf{end loop}}
  \newcommand{\Call}[2]{\text{\textsc{#1}}(#2)}
  \newcommand{\Comment}[1]{\hfill\(\triangleright\) \textit{#1}}
  \newcommand{\Return}{\textbf{return}\space}
\fi
\usepackage{tikz}
\usetikzlibrary{arrows.meta}
\usepackage{xspace}
\usepackage[hidelinks]{hyperref}
\hypersetup{pdftitle={The Bit Complexity of Leader Election on Oriented Rings},pdfauthor={Jérémie Chalopin, Yi-Jun Chang, Giuseppe Antonio Di Luna, Haoran Zhou}}
\newcommand{\id}{\mathsf{ID}\xspace}
\newcommand{\idmin}{\id_{\min}}
\newcommand{\leader}{\textup{\textsc{leader}}}
\newcommand{\nonleader}{\textup{\textsc{nonleader}}}
\newcommand{\CW}{\mathrm{CW}}
\newcommand{\CCW}{\mathrm{CCW}}
\newtheorem{lemma}{Lemma}[section]
\newtheorem{theorem}[lemma]{Theorem}
\newtheorem{corollary}[lemma]{Corollary}
\theoremstyle{definition}
\newtheorem*{definition}{Definition}
\theoremstyle{plain}

\newtheorem*{upperagain}{Theorem~\ref{thm:election}}
\newtheorem*{loweragain}{Theorem~\ref{thm:lb-bits}}

\begin{document}
\begin{center}

{\LARGE\bfseries The Bit Complexity of Leader Election {on Oriented Rings}\par}
\vspace{12pt}
{\normalsize J\'er\'emie Chalopin\textsuperscript{1} \quad Yi-Jun Chang\textsuperscript{2} \quad
Giuseppe Antonio Di Luna\textsuperscript{3} \quad Haoran Zhou\textsuperscript{2}\par}
\vspace{12pt}
{\small
\textsuperscript{1}Aix Marseille Univ, CNRS, LIS, Marseille, France\\
\textsuperscript{2}National University of Singapore, Singapore\\
\textsuperscript{3}DIAG, Sapienza University of Rome, Italy\par}
\end{center}

\begin{abstract}
How many bits are needed to elect a leader deterministically on an
asynchronous oriented ring? For a ring of \(n\) processes with distinct identifiers from
\(\{1,\ldots,M\}\), the classical algorithm of Hirschberg and
Sinclair (Communications of the ACM 1980) uses
\(O(n\log n\log M)\) bits. Dinitz, Moran, and Rajsbaum
(Journal of the ACM 2008) proved a lower bound of \(\Omega(n\log M)\) bits
and explicitly pointed out the logarithmic gap between these
two bounds.

We close this long-standing gap.
We improve both the upper and lower bounds to obtain a tight
bound of
\[
  \Theta\!\left(n\log M\left(1+\frac{\log n}{\log\log M}\right)\right)
\]
bits. In particular, for \(O(\log n)\)-bit identifiers, the tight
bound is \(\Theta(n\log^2 n/\log\log n)\).
Our lower bound holds even if the processes know \(M\), whereas
our algorithm requires no prior knowledge of \(n\) or \(M\).

Perhaps surprisingly, we achieve the optimal bit complexity using
only one type of message, the single bit \(1\). Our algorithm
therefore works even in the \emph{content-oblivious} model
recently introduced by Censor-Hillel et al.\ (Distributed Computing 2023).
In this model, an adversary can
arbitrarily corrupt the contents of every message, so processes
can rely only on the arrival of messages and the ports at which
they arrive. Thus, we also settle the message complexity of
content-oblivious leader election on oriented rings, improving
the previous \(O(nM)\) upper bound of Frei et al.\ (Distributed
Computing 2026).
\end{abstract}

\paragraph{Disclosure of AI usage.} This work was developed through iterative collaboration between the authors, OpenAI Codex and Anthropic Fable 5.2, using multiple AI agents and models, including GPT-$\{6,6.2, 6.3\}$ Astra. The research proceeded through repeated rounds over several days. The human authors set the objectives, reviewed and suggested modifications to AI-proposed algorithmic constructions, and directed subsequent investigations. GPT-6 Astra developed constructions for comparison words and binary testing, which were progressively simplified through further exchanges between the authors and the AI. GPT-6.3 Astra discovered the matching lower bound and its proof.

\section{Introduction}

How many \emph{bits} are needed to elect a leader deterministically
on an asynchronous ring? Leader election on rings is a classical
problem in distributed computing, dating back to the seminal work of
Chang and Roberts~\cite{chang1979} and Le Lann~\cite{lelann1977}.
By the early 1980s, it was known that \(\Theta(n\log n)\) messages
are necessary and sufficient on a ring of \(n\)
processes~\cite{burns,franklin1982,hirschberg,pachl}. The bit complexity, however, remained open for decades.

We consider an \emph{oriented} ring, meaning that all processes
agree on which direction is clockwise. Each process can send
arbitrary nonempty binary strings to either neighbor.
Communication is \emph{asynchronous}, meaning that message delays
are finite but unbounded.

In \emph{leader election}, exactly one process must decide \leader\
and all others must decide \nonleader. We assume that the processes
have distinct positive integer identifiers. Without identifiers,
deterministic leader election is impossible even on an oriented
ring of size at least two~\cite{angluin}. Indeed, an adversary can
wake up all processes simultaneously and deliver identical messages
to corresponding ports in the same order, forcing all processes
to make the same decision.

Unless stated otherwise, we consider deterministic uniform algorithms.
By \emph{uniform}, we mean that each process initially knows only its
own identifier and is given no upper bound on \(n\) or on the identifiers.
The \emph{bit complexity} of an execution is the total number of
bits sent by all processes. We measure the worst-case bit complexity
in terms of the ring size \(n\) and the identifier range
\([M]=\{1,\ldots,M\}\).

\paragraph{Prior work.} 
In the seminal algorithm of Hirschberg and Sinclair~\cite{hirschberg},
each process is initially a candidate for leader. In each phase,
every remaining candidate sends its identifier in both directions
to find out whether there is a process with a larger identifier
within a certain distance. This distance starts at \(1\) and doubles
after each phase. Within \(O(\log n)\) phases, the process
with the largest identifier receives its own identifier back
and declares itself leader. The algorithm uses \(O(n\log n)\) messages, each of which
can be encoded using \(O(\log M)\) bits, giving an upper bound
of \(O(n\log n\log M)\) bits in total.

Dinitz, Moran, and Rajsbaum~\cite{dinitz2008} proved a lower
bound of \(\Omega(n\log M)\) bits. They explicitly highlighted
the gap between the two bounds and discussed how the lower
bound might be improved. How much of the \(\log n\) factor
in the upper bound is necessary?

\subsection{Our results}\label{sec:results}

In this paper, we close this long-standing gap by proving matching
upper and lower bounds on the bit complexity of deterministic leader
election on oriented rings. Our algorithm works even in the
\emph{content-oblivious} model, where every message is the single
bit \(1\), which we call a \emph{pulse}. The algorithm also
terminates \emph{quiescently}. When a process halts, it has consumed
all election pulses addressed to it, and no further election pulse
can arrive.

\newcommand{\upperstatement}{%
There is a deterministic uniform leader election algorithm for
asynchronous oriented rings in the content-oblivious model.
On every ring of \(n\) processes with distinct identifiers
from \([M]\), it sends
\[
  O\!\left(n\log M
    \left(1+\tfrac{\log n}{\log\log M}\right)\right)
  \quad\text{bits in total and}\quad
  O\!\left(\log M
    \left(1+\tfrac{\log n}{\log\log M}\right)\right)
  \quad\text{bits per edge.}
\]
Every execution terminates quiescently with exactly one leader,
who halts last.}
\begin{theorem}[Upper bound]\label{thm:election}
\upperstatement
\end{theorem}

Our second result shows that the bound on the total number of
bits is tight. The lower bound does not require quiescent
termination. It holds even if processes continue to communicate
indefinitely after deciding.

\newcommand{\lowerstatement}{%
Consider any deterministic leader election algorithm that is correct
on all asynchronous oriented rings with distinct identifiers from
\([M]\). The processes may initially know \(M\) and can send
arbitrary nonempty binary strings as messages.
For every \(1\le n\le M\), there exist an assignment of distinct
identifiers from \([M]\) to the \(n\) processes and an execution
in which the processes send
\[
  \Omega\!\left(n\log M
    \left(1+\frac{\log n}{\log\log M}\right)\right)
\]
bits in total by the time the last process decides.}
\begin{theorem}[Lower bound]\label{thm:lb-bits}
\lowerstatement
\end{theorem}

In particular, for \(M=n^{O(1)}\), we obtain a tight bound of
\(\Theta(n\log^2 n/\log\log n)\) bits, improving both the previous
upper bound of \(O(n\log^2 n)\) bits and the previous lower bound
of \(\Omega(n\log n)\) bits.

In fact, by taking \(M=n\), we see that the lower bound holds
even when the identifiers are exactly \(1,\ldots,n\). At first sight, this may seem
surprising. Why cannot we simply elect the process with
identifier~\(1\) without sending a single bit? The crucial observation
is that even if the processes know \(M\), they do not know that
\(n=M\). The process with identifier~\(1\) could indeed declare
itself the leader immediately, but how would the other processes
know that it is present? The same algorithm must also work on
smaller rings in which identifier~\(1\) is absent.

\paragraph{Implication 1: A separation between deterministic and randomized leader election.}
Abrahamson et al.~\cite{abrahamson} gave a randomized algorithm
that elects a leader with probability one using \(O(n\log M)\)
bits in expectation. Their algorithm works even on a
\emph{unidirectional} asynchronous ring of unknown size, where
each process can send messages only to its clockwise neighbor.
For \(O(\log n)\)-bit identifiers, it follows from
Theorem~\ref{thm:lb-bits} that randomization can save a factor
of \(\Omega(\log n/\log\log n)\) even when deterministic algorithms
are allowed to communicate in both directions.

\paragraph{Implication 2: A tight bound for maximum finding.}
In \emph{maximum finding}, the process with the largest identifier
must be elected. This is the version of leader election studied
in many classical papers~\cite{chang1979,franklin1982,hirschberg,peterson1982}.
Interestingly, Dinitz, Moran, and Rajsbaum~\cite{dinitz2008} showed
that this additional requirement can significantly increase the
bit complexity on paths. For example, when \(M=n^2\), leader election
takes only \(O(n)\) bits, whereas maximum finding requires
\(\Omega(n\log n)\) bits.

On oriented rings, the two problems have the same asymptotic bit
complexity. The lower bound follows immediately from leader election.
For the upper bound, we first run our leader election algorithm
as a subroutine. Since the elected process finishes last, it can
immediately send its identifier clockwise around the ring.
Each process forwards the larger of its own identifier and the
identifier it receives. Upon receiving the maximum identifier,
the elected process circulates it once around the ring.
These two traversals cost only \(O(n\log M)\) additional bits.

In fact, the same bound holds even in the content-oblivious model.
With a designated leader, the \texttt{ComputeOR} procedure of
Chalopin et al.~\cite{counting} allows all processes to determine
whether some identifier is at least a given threshold \(t\) using
\(O(n)\) pulses. By first doubling \(t\) to obtain an upper bound
on the maximum identifier and then performing binary search, all
processes can learn the maximum identifier using \(O(n\log M)\)
additional pulses.

\subsection{Content-oblivious leader election}\label{sec:co}

Censor-Hillel et al.~\cite{simulation} introduced the
\emph{content-oblivious} model to study fault tolerance in networks
where an adversary can corrupt the contents of \emph{every} message.
The adversary cannot insert or delete messages, so a process can
still tell that a message has arrived and through which port.
A content-oblivious algorithm relies only on this information,
treating each message as a pulse.

\paragraph{The significance of leader election.}
On 2-edge-connected networks, solving \emph{any} distributed task
that is solvable in the standard message-passing model reduces
to leader election in the content-oblivious model. Indeed,
Censor-Hillel et al.~\cite{simulation} showed that given a
designated leader, one can simulate any ordinary message-passing
algorithm using only pulses.

On oriented rings, this simulation can even be made \emph{asymptotically
optimal}. Chalopin et al.~\cite{counting} showed that once a leader
has been elected, no further preprocessing is needed, and it takes
only \(O(b)\) pulses per process to simulate a synchronous round
in which each process sends a \(b\)-bit message to each neighbor.

We must ensure that no process mistakes a pulse during leader election 
for a pulse of the simulation. Our algorithm terminates quiescently
with the leader finishing last, so no pulses from the leader election algorithm remain in
transit when the leader starts the simulation.

\paragraph{Content-oblivious leader election on rings.}
Much of the work on content-oblivious computation has focused on
rings, which are the simplest 2-edge-connected networks. Several
papers have examined how a common orientation and prior knowledge
of the ring size affect the number of pulses needed to elect a
leader~\cite{networks,nonuniform,rings}. Chalopin et al.~\cite{counting} also studied counting, summation,
and minimum finding on oriented rings with a designated leader.
For \emph{counting}, where every process must learn the ring size,
they proved a lower bound of \(\Omega(n\log n)\) pulses even with
distinct identifiers. They showed that \(O(n^{3/2})\) pulses suffice
without identifiers and \(O(n\log^2 n)\) pulses suffice with distinct
\(O(\log n)\)-bit identifiers. The latter bound holds even without
a designated leader, since we can first elect one using only
\(O(n\log^2 n/\log\log n)\) pulses by Theorem~\ref{thm:election}.

On oriented rings, Frei et al.~\cite[Theorem~1]{rings} gave a
uniform algorithm that terminates quiescently using at most
\(n(2M+1)\) pulses. They also proved a lower bound of
\(\Omega(n\log M)\) pulses for quiescently terminating algorithms,
even when all processes know \(M\)~\cite[Theorem~6]{rings}.

Their extension to \emph{unoriented} rings achieves the same upper
bound but only \emph{stabilizes}: the outputs eventually become
correct and communication ceases, but the processes do not detect
completion. Chalopin et al.~\cite{networks} subsequently showed
that \(O(nM)\) pulses suffice for uniform leader election with
quiescent termination even on unoriented rings.

On oriented rings, Chalopin et al.~\cite{nonuniform} obtained a
logarithmic dependence on \(M\) in the \emph{non-uniform} setting.
Given an upper bound \(U\ge n\) on the ring size, their algorithm
uses \(O(nU\log\idmin)\) pulses, where \(\idmin\) is the smallest
identifier on the ring.

In the \emph{uniform} setting, our algorithm reduces the dependence
on \(M\) from linear to polylogarithmic. Since each pulse can be
represented by a single bit, Theorem~\ref{thm:lb-bits} gives a
matching lower bound on the number of pulses.
Table~\ref{tab:comparison} summarizes these results.

\begin{table}[ht!]
\centering
\small
\renewcommand{\arraystretch}{1.35}
\setlength{\tabcolsep}{10pt}
\begin{tabularx}{\linewidth}{ll>{\raggedright\arraybackslash}Xl}
\toprule
\textbf{Reference} & \textbf{Ring} & \textbf{Prior knowledge} &
  \textbf{Number of pulses}\\
\midrule
\multicolumn{4}{l}{\emph{Upper bounds}}\\
Frei et al.~\cite{rings} & Oriented & None & \(O(nM)\)\\
Chalopin et al.~\cite{networks} & Unoriented & None & \(O(nM)\)\\
Chalopin et al.~\cite{nonuniform} & Oriented & Bound \(U\ge n\) &
  \(O(nU\log\idmin)\)\\
\rowcolor{gray!12}
\textbf{This work} (Thm.~\ref{thm:election}) & Oriented & None &
  \(O\!\left(n\log M\left(1+\frac{\log n}{\log\log M}\right)\right)\)\\
\midrule
\multicolumn{4}{l}{\emph{Lower bounds}}\\
Frei et al.~\cite{rings} & Oriented & \(M\) known, \(n\) unknown &
  \(\Omega(n\log M)\)\\
\rowcolor{gray!12}
\textbf{This work} (Thm.~\ref{thm:lb-bits}) & Oriented &
  \(M\) known, \(n\) unknown &
  \(\Omega\!\left(n\log M\left(1+\frac{\log n}{\log\log M}\right)\right)\)\\
\bottomrule
\end{tabularx}
\caption{Message complexity of deterministic content-oblivious leader
election on asynchronous rings with identifiers from \([M]\).
All upper bounds guarantee quiescent termination. Our lower bound
holds even if processes continue sending pulses after deciding.}
\label{tab:comparison}
\end{table}

\subsection{Additional related work}\label{sec:related}

\paragraph{Leader election beyond rings.}
A natural generalization of a ring is an \emph{Eulerian} network,
a connected network in which every process has even degree.
Frei et al.~\cite{eulerian} extended \emph{uniform} content-oblivious
leader election from unoriented rings to all Eulerian networks.
Their algorithm uses at most \(4m(M+1)\) pulses, where \(m\) is
the number of edges, and terminates quiescently with the leader
halting last.

Frei et al.~\cite{eulerian} also gave a local criterion for composing
content-oblivious algorithms. In Section~\ref{sec:composition},
we adapt their criterion to our model and use it to prove that
the subroutines of our algorithm are composable.

For general 2-edge-connected networks, Chalopin et al.~\cite{networks}
gave a \emph{non-uniform} leader election algorithm. Given an upper
bound \(U\ge n\) on the number of processes, their algorithm uses
\(O(mU\idmin)\) pulses, where \(\idmin\) is the smallest identifier
in the network.

\paragraph{The role of 2-edge-connectivity.}
Censor-Hillel et al.~\cite{simulation} showed that two parties
connected by a single edge cannot compute a nonconstant function
of their private inputs in the content-oblivious model.
This extends to any network with a bridge, as each party can
simulate all the processes on one side of the bridge.
Thus, in a sense, no nontrivial computation is possible without
2-edge-connectivity.

Nevertheless, Chang, Chen, and Zhou~\cite{trees} showed that
knowledge of the topology can make leader election possible on some trees. Call a tree \emph{edge-symmetric} if removing some edge
leaves two isomorphic trees rooted at the endpoints of that edge.
With the topology known, terminating leader election is possible
exactly on trees that are not edge-symmetric. Their algorithm uses
\(O(n^2)\) pulses, terminates quiescently, and works even without
identifiers. Their impossibility result holds even with distinct
identifiers and randomization.

\paragraph{The beeping model.}
In the \emph{beeping model}~\cite{cornejo}, processes also
communicate using a single type of signal. In each \emph{synchronous}
round, a process either beeps or listens. A listening process
learns only whether at least one of its neighbors beeped.
Dufoulon, Burman, and Beauquier~\cite{dufoulon} and F\"orster,
Seidel, and Wattenhofer~\cite{forster} studied deterministic leader
election in this model.

\section{System Model}\label{sec:model}

\paragraph{Oriented rings.}
We consider a ring of \(n\ge 1\) processes \(p_0,\ldots,p_{n-1}\)
in clockwise order, with indices taken modulo \(n\).
All processes agree on the clockwise (\(\CW\)) and counterclockwise
(\(\CCW\)) directions and can communicate in both directions.
We refer to messages by their direction of travel. For example,
\(p_j\) sends \(\CW\) messages to \(p_{j+1}\) and receives
\(\CW\) messages from \(p_{j-1}\).

Each process has two distinct ports. For \(n=1\), they are the
two ends of a loop. For \(n=2\), the two processes are connected
by two parallel edges.

\paragraph{Identifiers and prior knowledge.}
Each process \(p_j\) has a distinct identifier
\(\id_j\in[M]=\{1,\ldots,M\}\). The identifier \(M\) need not
occur on the ring.

Unless stated otherwise, algorithms are deterministic and uniform.
In a \emph{uniform} algorithm, each process initially knows only
its own identifier and has no upper bound on \(n\) or on the
identifiers. The same algorithm must work for all ring sizes and
all assignments of distinct positive integer identifiers.

For the lower bound, we allow all processes to know \(M\). For
each fixed \(M\), the same algorithm must still work for every
\(1\le n\le M\) and every assignment of distinct identifiers
from \([M]\).

\paragraph{Asynchronous message passing.}
A message is an arbitrary nonempty binary string. Each edge has
one FIFO channel in each direction. Processes share no clock and
do not fail. The adversary schedules wake-ups and message
deliveries. Message delays are finite but unbounded. The sender
is not notified of delivery.

A delivered message joins the input queue at the receiving port.
The recipient can observe its contents and direction of travel.
A message delivered before wake-up stays queued and does not wake
the process.

At wake-up and on each subsequent message arrival before it halts,
a process may update its state and send messages. Within finitely
many local steps, it either halts or waits for further input.
We consider only \emph{fair} executions, in which every process
eventually wakes up, every message is eventually delivered, and
every enabled local instruction is eventually executed.

\paragraph{Leader election and bit complexity.}
Each process must eventually make an irrevocable decision.
Exactly one process must decide \leader\ and all others must
decide \nonleader. A process may continue to communicate after
deciding.

We measure \emph{bit complexity} by the total number of bits sent
by all processes. We take the worst case over all executions on
rings of size \(n\) with distinct identifiers from \([M]\).
All logarithms are to base two. 

\paragraph{Content-oblivious communication.}
The \emph{content-oblivious} model is the special case in which
every message is the single bit \(1\), called a \emph{pulse}.
Thus, the number of pulses sent equals the number of bits sent.
Since pulses on the same channel are indistinguishable, we may
assume FIFO delivery without loss of generality~\cite{counting}.

In our algorithm, \emph{receive \(\CW\)} consumes the first queued
pulse that traveled clockwise, and \emph{receive \(\CCW\)} is
defined analogously. The instruction \emph{receive either} consumes
the first pulse from either queue and returns its direction of
travel, choosing \(\CW\) if both queues are nonempty. Each
instruction consumes an eligible pulse immediately if one is
available and waits otherwise.

\paragraph{Termination.}
We say that a leader election algorithm \emph{terminates} if
each process halts upon deciding \leader\ or \nonleader.
Termination is \emph{quiescent} if every pulse sent by the
algorithm is consumed by the time its recipient halts~\cite{rings}.

Our algorithm terminates quiescently, and the leader is the last
process to halt. By then, every other process has finished the
election, and all election pulses have been delivered and consumed.

\section{Technical Overview}\label{sec:warm-up}

In this section, we present an overview of our algorithm
and the matching lower bound. 

The rough idea behind our upper bound is that with
\(O(\log M)\) bits of communication per process, we can
reduce the number of candidates by a factor of
\(\Omega(\log M)\) or leave a single candidate.
Starting with \(n\) candidates, \(O(1+\log n/\log\log M)\)
such steps suffice.

For the lower bound, we start with paths of constant size
and repeatedly merge them into longer ones. Each path comes
with an execution in which no message is delivered across
either end. Each merging step increases the path size by a
factor of \(O(\log M)\) and forces \(\Omega(\log M)\)
additional bits of communication per process on average.
Since the ring size is \(n\), we can carry out this construction
for \(\Omega(1+\log n/\log\log M)\) levels.

\subsection{A warm-up algorithm}
We begin with a simple leader election algorithm for oriented rings
in the \emph{non-uniform} setting, where every process knows an
upper bound \(M\) on the largest identifier and a common upper
bound \(U\ge n\) on the ring size. When \(U=O(n)\), this algorithm
achieves the desired bit complexity. We then show how to remove
both assumptions and obtain a uniform algorithm with the same
asymptotic bit complexity.

Every process starts as a \emph{candidate}. A process that withdraws
becomes a \emph{relay} and forwards pulses for the remaining candidates.

\paragraph{The binary test.}
We use a \emph{binary test} to eliminate candidates based on individual bits
of their identifiers, while preserving at least one candidate.
Each candidate enters a binary test with one bit. Consider the candidates
entering the test in clockwise order, ignoring the relays between them.
Starting with at least one candidate, the binary test has the following properties.
\begin{enumerate}
\item Every process completes the test.
\item Every candidate using \(1\) survives. If two consecutive candidates
use \(1,0\), the candidate using \(0\) withdraws. Other candidates
using \(0\) may also withdraw.
\item At least one candidate survives, even when all bits are \(0\).
\item Exactly two pulses cross each edge, one in each direction.
\end{enumerate}
We may compose these tests by letting each process start the next test
as soon as it completes the current one. The four properties still hold
for each test, even when processes are executing different tests at the
same time.

We describe the binary test and prove its properties in
Section~\ref{sec:binary-test}, where Table~\ref{tab:binary-test} lists
the instructions for each role. Its composability follows from the criterion in Section~\ref{sec:composition}.

\paragraph{Scanning the identifiers.}
Each process writes its identifier using
\(\lceil\log(M+1)\rceil\) bits, adding leading zeros when necessary.
A \emph{scan} runs one binary test for each bit position, from most to
least significant. Candidates use the corresponding bit of their own
identifier. A process that withdraws acts as a \emph{relay} in all later tests.

Any two distinct identifiers differ in at least one bit position. We use this fact to show that if at least two candidates survive a scan, then that scan reduces the number of candidates by a constant factor.

\begin{lemma}\label{lem:warm-up-scan}
If \(m\) candidates enter a scan and \(p\ge2\) survive it, then
\(m\ge3p/2\).
\end{lemma}

\begin{proof}
Consider the \(p\) candidates that survive the entire scan, listed
in clockwise order. There are \(p\) consecutive pairs of survivors,
including the last followed by the first. For each pair, count the
bit positions at which their identifiers differ. Since the identifiers
are distinct, each pair contributes at least one difference, giving
at least \(p\) differences in total.

At each bit position, the cyclic list of survivors has equally many
changes from \(1\) to \(0\) and from \(0\) to \(1\). Thus exactly
half of the differences counted above are \(1\)-to-\(0\) changes,
giving at least \(p/2\) such changes.

We now show that each \(1\)-to-\(0\) change forces a distinct
withdrawal. Consider any consecutive pair of survivors \(u,v\)
and any bit position at which \(u\) has bit \(1\) and \(v\) has
bit \(0\). Among the candidates entering the corresponding binary
test, walk clockwise from \(u\) toward \(v\). The first candidate
using \(0\) is immediately preceded by a candidate using \(1\),
so it withdraws. This candidate cannot be \(v\), since \(v\)
survives the entire scan. Thus a candidate strictly between \(u\)
and \(v\) must withdraw during this test.

Each candidate that withdraws lies between a unique pair of
consecutive survivors and can withdraw at only one bit position. Thus
the \(1\)-to-\(0\) changes force at least \(p/2\) distinct withdrawals,
so \(m-p\ge p/2\) and hence \(m\ge 3p/2\).
\end{proof}

\paragraph{Repeating scans.}
By Lemma~\ref{lem:warm-up-scan}, each scan either leaves a single
candidate or reduces the number of candidates by a factor of at least
\(3/2\). Since there are initially at most \(U\) candidates and a sole
candidate always survives, it suffices for every process to run
\[
  r=\left\lceil\frac{\log U}{\log(3/2)}\right\rceil
\]
scans to ensure that exactly one candidate remains.

After completing its \(r\) scans, each process halts as \leader\ if
it is still a candidate, and as \nonleader\ otherwise.

\paragraph{Communication cost.}
A scan uses \(O(\log M)\) binary tests, each costing \(2n\) pulses.
The \(r=O(\log U)\) scans therefore use
\[
  O\!\left(n\log M\log U\right)
\]
pulses in total, and \(O(\log M\log U)\) across each edge.

\paragraph{Improving the bit complexity via error-correcting codes.}
When \(U=O(n)\), the bound above is \(O(n\log M\log n)\), which
falls short of our claimed bound by a factor of
\(O(\log\log M)\). We close this gap by reducing the number of
scans while keeping the cost of each scan at \(O(n\log M)\).

The proof of Lemma~\ref{lem:warm-up-scan} uses only the fact that two
distinct identifiers differ in at least one position. To force more
withdrawals per scan, we encode the identifiers so that they differ in
many positions. Since every process knows \(M\), all processes
can use the same error-correcting code to encode their
identifiers as words of length \(O(\log M)\)
such that any two distinct codewords differ in
\(\Omega(\log M)\) positions.

We now scan the codewords in place of the identifiers. If \(p\ge 2\)
candidates survive a scan, the \(p\) pairs of consecutive survivors
contribute \(\Omega(p\,\log M)\) differing positions in total. As in the proof
of the lemma, half of these differences are \(1\)-to-\(0\) changes,
and each forces a distinct withdrawal. Thus each scan either leaves a
single candidate or reduces the number of candidates by a factor of
\(\Omega(\log M)\). Hence
\(O(1+\log U/\log\log M)\) scans suffice, each
using \(O(n\log M)\) pulses. When \(U=O(n)\), the total number of pulses sent is
\[
  O\!\left(n\log M
    \left(1+\frac{\log n}{\log\log M}\right)\right),
\]
as desired.

\subsection{Overview of the upper bound}

In the warm-up, the processes use the upper bound \(M\) on the
largest identifier to choose how many bits to scan and an upper
bound \(U\) on the ring size to decide how many scans to run. We now turn this into a uniform
algorithm by removing both assumptions. We keep the same binary test
and organize the election into stages. In each stage, every candidate
uses a binary word in place of its identifier, and the processes scan
these words once. The words grow longer from one stage to the next.
After each scan, the processes run a notification test to help a
surviving candidate determine whether it was already the only candidate
when the scan began.
The stage ends with a checkpoint that either completes the election
or starts the next stage.

\paragraph[Choosing words without knowing M.]{Choosing words without knowing \(M\).}
In the warm-up, knowing \(M\) lets the processes agree on the number of bits to scan. In the uniform
algorithm, the processes begin with \(h=1\) and double \(h\) whenever
they proceed to the next stage. At stage \(h\), we call a candidate
\emph{small} if its identifier fits in \(h\) bits, and \emph{large} otherwise. Thus a candidate is small if its identifier is less than \(2^h\).

During the scan, each candidate uses a binary \emph{comparison word}
of length \(O(h)\) in place of its identifier. All large candidates use the all-ones
word, so they survive every binary test in the scan.
Each small candidate chooses its comparison word based on its identifier in such a way that the word for each
small identifier differs from the word for every other identifier in \(\Omega(h)\) positions. Once all remaining candidates are small,
the same argument as in the warm-up shows that a scan either leaves a
single candidate or reduces the number of candidates by a factor of \(\Omega(h)\) (Lemma~\ref{lem:scan-withdrawals}).

Once all remaining candidates are small, it would suffice to keep
scanning the same words, as in the warm-up. In the uniform algorithm,
however, the processes have no way to tell when all remaining candidates
are small, so they continue to double \(h\). We choose the comparison words
so that, for every identifier already small at stage \(h\), its word
at stage \(2h\) consists of two copies of its word at stage \(h\). Thus,
if all remaining candidates are small at stage \(h\), a scan at
stage \(2h\) is the same as two scans using the words at stage \(h\). Similarly, a scan at stage \(4h\) is the same as four scans using the words at stage \(h\). Therefore, once all remaining candidates are small at stage \(h\), the
uniform algorithm effectively keeps scanning the same
words, as in the warm-up, even as \(h\) continues to double.

\paragraph{Detecting solitude without knowing \(U\).}
In the warm-up, the bound \(U\) tells the processes how many scans
suffice to leave a single candidate. Without \(U\), the processes
instead run a \emph{notification test} after each scan. This test lets each
small candidate that survives the scan determine whether it was already
the only candidate when the scan began.

We briefly explain how the notification test works. Consider a small survivor \(v\). If another
candidate entered the scan, let \(u\) be the candidate immediately
preceding \(v\) in clockwise order at the start of the scan. The
comparison words are chosen so that, at some position, \(u\) has
bit \(1\) and \(v\) has bit \(0\). If \(u\) had also survived the
scan, the two would have remained consecutive, so the binary test at
that position would have forced \(v\) to withdraw. Thus \(u\) must
have withdrawn during the scan. It then serves as a \emph{witness}
and notifies \(v\). If \(v\) entered the scan alone, there is no
witness to notify it. Hence \(v\) receives no notification exactly
when it was the only candidate at the start of the scan
(Lemma~\ref{lem:solitude}).

\paragraph{The checkpoint.}
The checkpoint uses the outcome of the notification test to decide
whether to end the election or proceed to the next stage.

If a small survivor received no notification, it knows that it was
the only candidate when the scan began. It announces its election by
sending a clockwise pulse. Every other process forwards this pulse
and halts as \nonleader. When the pulse returns,
the candidate halts as \leader.

Otherwise, every surviving candidate is either large or received a
notification. In this case, the election continues. Each surviving
candidate sends a counterclockwise pulse and waits to receive one.
Each relay waits for a counterclockwise pulse and forwards it.
As soon as a process completes its part in this exchange, it proceeds
to the next stage (Lemma~\ref{lem:checkpoint}).

\subsection{Overview of the lower bound}\label{sec:overview-lb}

We prove Theorem~\ref{thm:lb-bits} separately for small and large
rings. We begin with the easier case of small rings, where
\(n\le(\log M)^4\). Since \(\log n/\log\log M\le 4\), the existing
\(\Omega(n\log M)\)-bit lower bound of Dinitz, Moran, and
Rajsbaum~\cite{dinitz2008} already settles this case.

For completeness, we still give a self-contained proof using the
\emph{solitude pattern} argument of Frei et al.~\cite[proof of
Theorem~6]{rings}, see also~\cite{nonuniform}.
The same idea will play a central role in our proof for large rings.

\begin{lemma}[Small rings]\label{lem:small-rings}
Consider any deterministic leader election algorithm
that is correct on all asynchronous oriented rings with distinct
identifiers from \([M]\). The processes may know \(M\).
For every \(1\le n\le(\log M)^4\), there is a ring of \(n\)
processes with distinct identifiers from \([M]\) and an
execution in which all processes wake up simultaneously and
send \(\Omega(n\log M)\) bits in total before any process decides.
\end{lemma}

\begin{proof}
 For each \(x\in[M]\), fix an execution on a ring consisting of
a single process with identifier \(x\). Every message the process
sends is delivered back to itself, and the process must eventually
decide \leader.

We follow each execution until the process decides or the next
message delivery would bring the total number of bits received
to at least \(\lfloor(\log M)/6\rfloor\), whichever comes first.
In the latter case, we stop just before delivering that message.

The \emph{solitude pattern} of an identifier is the
sequence of messages delivered up to this point, including
their directions. We encode each delivered bit using three bits
specifying its value, its direction of travel, and whether it
ends a message. Thus, the number of possible patterns is at most
\[
  \sum_{k=0}^{\lfloor(\log M)/6\rfloor-1} 8^k
  < 8^{\lfloor(\log M)/6\rfloor}
  \le \sqrt M.
\]
By the pigeonhole principle, at least \(\sqrt M\) identifiers
share the same solitude pattern.

Form a ring using any set of distinct identifiers with the same
solitude pattern and wake up all processes simultaneously.
We replay the common pattern one message at a time, delivering
each message on every channel in the indicated direction before
proceeding to the next message. This is possible because,
inductively, each process receives from its neighbors exactly
what it received from itself when it was alone.

By the time we stop, at most one of these processes
can have decided in its solo execution. Indeed, any such
decision must be \leader. If two processes had already decided,
replaying the pattern on the corresponding two-process ring
would give us two leaders.

Since \(\sqrt M-1\ge(\log M)^4\) for sufficiently large
\(M\), we can choose \(n\) identifiers whose processes are still
undecided. Each of these processes has already \emph{sent} at
least \(\lfloor(\log M)/6\rfloor\) bits, since the message that
would bring the total to this threshold is already in transit.
Replaying their common pattern therefore forces \(\Omega(n\log M)\)
bits to be sent before any process decides.
\end{proof}

\paragraph{Large rings.}
We now turn to large rings, where \(n>(\log M)^4\).
The rough idea is to repeatedly merge paths into longer ones.
At each step, we apply a variant of the solitude pattern argument
in which paths play the role of individual processes.

A \emph{prepared path} is a path with a given
execution in which no message is delivered across either end.
We can therefore place the path anywhere on a ring and replay
the same execution.

Our \emph{merging lemma} (Lemma~\ref{lem:bits-merge})
applies whenever we have sufficiently many short prepared paths
of equal size with disjoint sets of identifiers.
The merging lemma combines \(O(\log M)\) prepared paths into one longer
prepared path and delivers \(\Omega(\log M)\) additional bits
per process on average.

Starting with paths of constant size, we can repeat this merging
step \(\Omega(\log n/\log\log M)\) times, as the ring size is $n$. This gives the
desired lower bound of \(\Omega(n\log M\cdot\log n/\log\log M)\)
bits.

\paragraph{Limiting the number of communication patterns.}
In the proof for small rings, the key observation was that
there were far fewer solitude patterns than identifiers, so
that we may choose many identifiers with the same pattern.
We now divide the prepared paths into two groups
\(X\) and \(Y\) and associate a communication pattern with
each pair of paths from different groups.
To keep the number of possible patterns small, we record
only the communication across two carefully chosen edges.

Consider two prepared paths \(A\) and \(B\) of equal size.
We form the ring \(AB\) and replay the given executions on
\(A\) and \(B\). We then let the algorithm continue, counting
only the additional bits delivered from this point on.

Number the edges within each path in clockwise order.
We say that position \(i\) is \emph{light} if the total number
of bits delivered across the two edges numbered \(i\), one in
\(A\) and one in \(B\), is less than a small constant fraction
of \(\log M\). We stop as soon as a leader is elected or only
one light position remains. Since each delivery affects at most
one position, at least one light position remains when we stop.

We cut both paths at the same light position, dividing the ring
into two pieces of equal size. To see the motivation behind our
stopping rule, suppose that no leader has been elected. Every
position except the one we cut accounts for \(\Omega(\log M)\)
additional bits. Thus, the two pieces together account for
\(\Omega(\log M)\) additional bits of communication per process
on average.

At the same time, only a small constant fraction of \(\log M\)
bits have been communicated between the two pieces.
Regardless of their internal behavior, the entire interaction
between the two pieces can therefore be described by a short
sequence of messages.

For each such message, we record its contents, its direction
of travel, and whether it crosses the cut in the path
from \(X\) or the path from \(Y\). This record plays the role
of a solitude pattern. Together with the cut position, it
defines the \emph{color} of \(AB\).

\paragraph{Merging paths.}
Since the cut position is light, there are few possible
records, so the total number of colors is small. Similar to
the proof for small rings, if we are given sufficiently many
prepared paths, then by the pigeonhole principle, some color
occurs on many pairs. In fact, there are enough such pairs
to find a sequence of \(\Theta(\log M)\) distinct paths
\(A,B,C,D,\ldots\), alternating between \(X\) and \(Y\),
such that \(AB,BC,CD,\ldots\) all have the same color.

We concatenate the paths in this order and replay the common
record one message at a time. Consider, for example, the cut
in \(B\). The piece to its left replays its part of the
execution on \(AB\), and the piece to its right replays its
part of the execution on \(BC\). This is possible because
the two executions agree on every delivery across the cut,
regardless of their internal behavior.

If we could arrange the paths in a ring so that all consecutive
pairs had the same color, every piece could complete its replay,
just as in the proof for small rings. Our goal, however, is to
construct a prepared path. Since we cannot deliver messages
across either end of the path, some pieces near the two ends
may be unable to complete their replay.

The key observation is that the effect of a missing message
can propagate inward by at most one piece per message in the
common record. Since the record contains at most a small
constant times \(\log M\) messages, only this many pieces
at each end can be affected. By choosing the length of the
sequence to be a sufficiently large constant times \(\log M\),
we can ensure that a constant fraction of the pieces complete
their replay.

Finally, consider the two orders \(ABCD\cdots\) and
\(\cdots DCBA\), keeping the orientation of each path unchanged.
For each consecutive pair \(A,B\), the forward order gives us
one piece of the ring \(AB\), and the reverse order gives us
the other. By averaging, at least one of the two orders gives
the desired \(\Omega(\log M)\) additional bits of communication
per process on average.

\subsection{Roadmap}
We prove the upper bound (Theorem~\ref{thm:election}) in Sections~\ref{sec:composition}--\ref{sec:cost}.
Section~\ref{sec:composition} introduces the notion of \(b\)-balanced
procedures and shows that they are composable.
Section~\ref{sec:binary-test} presents the binary test and proves
its properties.
Section~\ref{sec:notification} presents the notification test.
Section~\ref{sec:inherited-comparison-words} constructs the
comparison words and bounds the withdrawals forced by their scans.
Section~\ref{sec:election} gives the full algorithm, proves solitude
detection and the checkpoint's properties, and establishes
correctness and termination. Section~\ref{sec:cost} bounds its
communication cost.
We prove the lower bound (Theorem~\ref{thm:lb-bits}) in Section~\ref{sec:lb-bits}.

\section{Composability}\label{sec:composition}

In our algorithm, each process starts the next procedure as soon as it
finishes the current one. Since the system is asynchronous, a process
may already be executing the next procedure \(B\) while its neighbor
is still executing the current procedure \(A\). How can we ensure that
pulses sent during \(B\) are never confused with those sent during \(A\)?

We say that a procedure \(A\) is \emph{composable} if every process
can start an arbitrary procedure \(B\) as soon as it finishes \(A\),
and the two procedures can still be analyzed separately. More precisely,
every process finishes \(A\), each receive consumes a pulse sent during
the same procedure, and the steps and pulse deliveries of each procedure,
in their original order, form a valid execution of that procedure on
its own. We call an execution of a procedure on its own, starting with
empty channels and input queues, an \emph{isolated execution}.
In the isolated execution of \(B\), each process wakes when it finishes
\(A\), in the state returned by \(A\).

The main idea is to count the number of pulses exchanged across each
edge. We say that a process \emph{uses} a port whenever it sends or
consumes a pulse at that port. For example, sending clockwise and
receiving counterclockwise use the same port. We use a simplified version of the composability criterion of
Frei et al.~\cite[Section~3.2]{eulerian}, tailored to our setting.
For completeness, we give a self-contained proof following their
counting argument.

For the composability criterion below, we consider procedures
that access their input queues only through the three receive
instructions defined in Section~\ref{sec:model}. In particular,
a pulse can affect the local computation only when it is consumed.

\begin{definition}[\(b\)-balanced procedures]
Fix an oriented ring and the initial states of the processes.
For an integer \(b\ge 1\), a procedure \(A\) is \emph{\(b\)-balanced}
if it satisfies the following two conditions:
\begin{enumerate}
    \item \emph{Balanced communication.}
Under any pattern of pulse deliveries, each process uses
each port at most \(b\) times during \(A\). When it finishes \(A\),
it has used each port exactly \(b\) times and has sent exactly \(b\)
pulses and consumed exactly \(b\) pulses in total.
    \item \emph{Termination.}
    In every isolated execution of \(A\), every process finishes \(A\).
\end{enumerate}
\end{definition}

Observe that we require only termination in the second condition.
Quiescent termination follows from the two conditions together.
Indeed, consider an isolated execution of \(A\). Since every process
finishes \(A\), each process sends and consumes exactly \(b\) pulses.
Thus, \(nb\) pulses are sent and \(nb\) pulses are consumed in total.
Since each consumption accounts for a distinct pulse previously sent,
every pulse sent during \(A\) must be consumed. In particular, no
pulse can arrive at a process after it finishes \(A\), since that
process would never consume it.

\begin{theorem}[Composability]\label{thm:composition}
Every \(b\)-balanced procedure is composable.
\end{theorem}

\begin{proof}
Consider an execution in which each process starts \(B\) as soon as
it finishes \(A\), with all channels and input queues initially empty.
Fix an edge with endpoints \(u\) and \(v\), and suppose that \(u\)
has finished \(A\) while \(v\) is still executing \(A\).
Let \(s\) and \(r\) be the numbers of pulses that \(u\) sent and
consumed, respectively, across this edge during \(A\).
Since \(A\) is \(b\)-balanced, we have
\[
    s+r=b.
\]
The same bound \(b\) also applies to the port at the other
endpoint \(v\).

\paragraph{\(A\) never consumes a pulse sent during \(B\).}
Suppose that a pulse sent by \(u\) during \(B\) arrives at \(v\)
while \(v\) is still executing \(A\). We claim that this pulse must
remain in the input queue until \(v\) finishes \(A\).

To see this, consider what must happen before \(v\) can consume
this pulse.
\begin{itemize}
    \item Since \(u\) has already consumed \(r\) pulses from \(v\),
    \(v\) must have already sent at least \(r\) pulses to \(u\).
    \item By FIFO, \(v\) must first consume all \(s\) pulses that
    \(u\) sent during \(A\).
\end{itemize}
Thus, before \(v\) can consume the pulse sent during \(B\), it must
have already used its port on this edge at least \(r+s=b\) times.
If \(v\) were still executing \(A\), consuming this pulse would be
at least its \((b+1)\)-st use of the port, contradicting balanced
communication. The pulse therefore stays queued until \(v\) finishes
\(A\), even though \(v\) has no way to tell which procedure sent it.

Since a pulse can affect the local computation only when it
is consumed, removing all steps of \(B\) and the deliveries
of its pulses preserves the execution of \(A\). What remains
is an isolated execution of \(A\), in which every process
finishes \(A\) by the termination condition.

\paragraph{\(B\) never consumes a pulse sent during \(A\).}
Since every process finishes \(A\), balanced communication implies
that each process sends exactly \(b\) pulses and consumes exactly
\(b\) pulses during \(A\). Thus, over all \(n\) processes, exactly
\(nb\) pulses are sent and \(nb\) pulses are consumed during \(A\).
We have just shown that every pulse consumed during \(A\) was sent
during \(A\). Since no pulse can be consumed twice, these \(nb\)
consumptions account for all \(nb\) pulses sent during \(A\).
Consequently, by the time a process starts \(B\), it has already
consumed every pulse sent to it during \(A\). Hence no receive
in \(B\) can consume a pulse sent during \(A\).
Removing all steps
of \(A\) and the deliveries of its pulses thus gives an
isolated execution of \(B\).
\end{proof}

Composable procedures can themselves be composed to obtain a
composable procedure. This closure property was established by
Frei et al.~\cite[Lemma~7]{eulerian}. We include a short proof
for completeness.

\begin{lemma}[Closure under composition]\label{lem:composition-closure}
Suppose that \(A\) is composable and that \(B\) is composable
for every possible output of \(A\). Then the procedure obtained
by executing \(A\) followed by \(B\) is also composable.
\end{lemma}
\begin{proof}
Consider an arbitrary procedure \(C\) and an execution of \(A\)
followed by \(B\) and then \(C\).

By the composability of \(A\), every process finishes \(A\), and
removing all steps of \(A\) and the deliveries of its pulses leaves
an isolated execution of \(B\) followed by \(C\).
Similarly, by the composability of \(B\), every process finishes
\(B\), and further removing all steps of \(B\) and the deliveries
of its pulses leaves an isolated execution of \(C\).

Moreover, neither \(A\) nor \(B\) consumes any pulse sent during
\(C\). Thus removing all steps of \(C\) and the deliveries of its
pulses from the original execution preserves the outcome of every
receive in \(A\) and \(B\), giving an isolated execution of \(A\)
followed by \(B\). Hence the composition of \(A\) and \(B\) is
composable.
\end{proof}

\section{The Binary Test}
\label{sec:binary-test}

In this section, we present the \emph{binary test}, a procedure for eliminating
candidates based on their input bits. Each \emph{candidate} enters the binary test with a bit, either \(0\) or \(1\);
the other processes act as \emph{relays}. The test preserves every candidate
using \(1\) and eliminates any candidate using \(0\) whose preceding
candidate in clockwise order uses \(1\). This order refers to the
candidates entering the test, ignoring the relays between them.
If all candidates use \(0\), at least one still survives.

The instructions executed for each role are in Table~\ref{tab:binary-test}.
Every process sends and consumes one pulse in each direction.
The order of these actions depends on its role and, for a candidate,
its bit.

In the table, \(\CW\) and \(\CCW\) denote clockwise and counterclockwise
travel. A receive waits for a pulse traveling in the specified direction.
The instruction \emph{receive either} accepts either direction and
records the consumed pulse's direction in \(d\), choosing \(\CW\) if
both queues are nonempty. We write \(\bar d\) for the opposite direction.

\begin{table}[ht!]
\centering
\renewcommand{\arraystretch}{1.05}
\noindent\begin{tabular*}{\linewidth}{@{}l@{\extracolsep{\fill}}lll@{}}
\toprule
\textbf{Local step} & \textbf{Candidate using \(1\)} &
  \textbf{Candidate using \(0\)} & \textbf{Relay} \\
\midrule
1 & send \(\CCW\)    & send \(\CW\)                 & \(d\gets\text{receive either}\) \\
2 & receive \(\CCW\) & \(d\gets\text{receive either}\) & send \(d\)                 \\
3 & send \(\CW\)     & send \(\CCW\)                & receive \(\bar d\)             \\
4 & receive \(\CW\)  & receive \(\bar d\)           & send \(\bar d\)                \\
\midrule
Role after step 4 & candidate & candidate if \(d=\CW\), else relay & relay \\
\bottomrule
\end{tabular*}\par
\caption{Local instructions of the binary test.}
\label{tab:binary-test}
\end{table}

\begin{lemma}\label{lem:binary-test}
Suppose at least one candidate enters a binary test. Order the
entering candidates clockwise, skipping relays. In every execution,
the following hold.
\begin{enumerate}
\item\label{itm:binary-completion} \textup{Completion:} Every process
completes the test. By the time it completes, it has consumed every pulse
the test sends to it.
\item\label{itm:binary-elimination} \textup{Elimination:} Every candidate
using \(1\) survives. If two consecutive candidates use \(1\) and \(0\),
respectively, the second withdraws. Other candidates using \(0\) may also
withdraw.
\item\label{itm:binary-survival} \textup{Survival:} At least one entering
candidate survives, even if all candidates use \(0\). Relays remain relays.
\item\label{itm:binary-cost}
\textup{Cost:} Exactly one pulse crosses each
edge in each direction, for \(2n\) sends in total.
\end{enumerate}
\end{lemma}

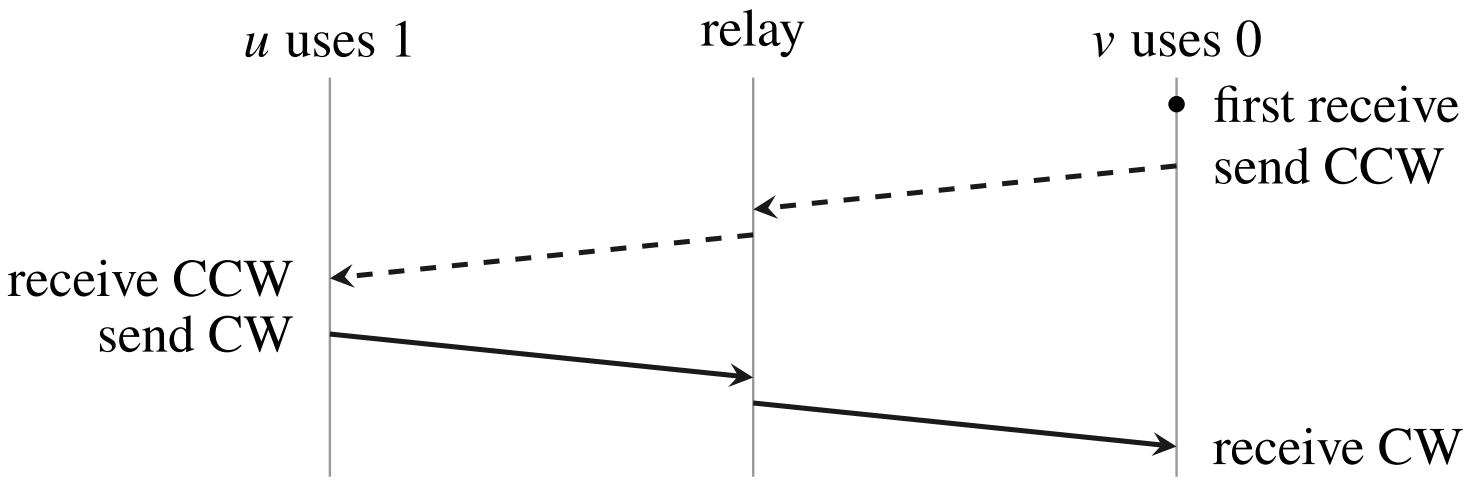
\begin{figure}[!ht]
\centering
\begin{tikzpicture}[x=1cm,y=.80cm,>=stealth,font=\small,
    pathline/.style={draw=black!40,line width=.45pt},
    pulse/.style={->,draw=black!90,line width=.95pt}]
  \node[above] at (0,.08) {\(u\) uses \(1\)};
  \node[above] at (2.8,.08) {relay};
  \node[above] at (5.6,.08) {\(v\) uses \(0\)};
  \foreach \x in {0,2.8,5.6} \draw[pathline] (\x,.08) -- (\x,-3.22);
  \fill (5.6,-.14) circle[radius=1.55pt];
  \node[right=3pt] at (5.6,-.14) {first receive};
  \node[right=3pt] at (5.6,-.65) {send \(\CCW\)};
  \node[left=3pt]  at (0,-1.58) {receive \(\CCW\)};
  \node[left=3pt]  at (0,-2.04) {send \(\CW\)};
  \node[right=3pt] at (5.6,-2.97) {receive \(\CW\)};
  \draw[pulse,dashed] (5.6,-.65) -- (2.8,-1.01);
  \draw[pulse,dashed] (2.8,-1.22) -- (0,-1.58);
  \draw[pulse] (0,-2.04) -- (2.8,-2.4);
  \draw[pulse] (2.8,-2.61) -- (5.6,-2.97);
\end{tikzpicture}
\caption{Why a \(0\) following a \(1\) must withdraw.}
\label{fig:binary-order}
\end{figure}

\begin{proof}
We first show that every candidate eventually sends a pulse in each
direction. The claims about completion and cost will then follow
directly.

Observe that each process sends at most one pulse in each direction.
Since a relay accepts pulses from either direction in either order
and forwards them in their original directions, every pulse sent by
a candidate eventually reaches the next candidate in its direction
of travel.

We begin by showing that every candidate eventually sends a
counterclockwise pulse. This is immediate for candidates using \(1\),
as they send counterclockwise at wake-up. Consider a candidate \(p\)
using \(0\), and let \(q\) be the next candidate clockwise from \(p\),
possibly \(p\) itself. At wake-up, \(p\) sends a clockwise pulse
toward \(q\). We claim that \(q\) eventually sends a counterclockwise
pulse back toward \(p\), regardless of its bit.
\begin{itemize}
    \item If \(q\) uses \(1\), then it sends counterclockwise at wake-up.
    \item If \(q\) uses \(0\), then it sends counterclockwise as soon as
    it completes its first receive. Since this receive accepts either
    direction, the clockwise pulse from \(p\) guarantees that it
    eventually completes.
\end{itemize}
Thus a counterclockwise pulse eventually reaches \(p\) from \(q\).
Since \(p\) also accepts either direction in its first receive,
it eventually completes this receive and sends counterclockwise.

It now follows that every candidate also sends a clockwise pulse.
Candidates using \(0\) do so at wake-up, while candidates using \(1\)
do so upon receiving a counterclockwise pulse from the next candidate
in clockwise order.

\paragraph{Claims~\ref{itm:binary-completion} and~\ref{itm:binary-cost}
(completion and cost).}
Consequently, every edge carries exactly one pulse in each direction.
Every relay forwards both pulses, and every candidate receives one
pulse from each direction. Thus every process completes the test
and has consumed all pulses addressed to it by the time it finishes.
This proves Claim~\ref{itm:binary-completion}. Since each of the
\(n\) edges carries exactly two pulses, the total number of pulses
sent is \(2n\), proving Claim~\ref{itm:binary-cost}.

\paragraph{Claim~\ref{itm:binary-elimination} (elimination).}
By Table~\ref{tab:binary-test}, every candidate using \(1\) survives,
and a candidate using \(0\) survives if and only if the first pulse
it consumes travels clockwise.

Consider two consecutive candidates \(u,v\) in clockwise order,
where \(u\) uses \(1\) and \(v\) uses \(0\). We show that \(v\)
cannot receive a clockwise pulse first. Indeed, the clockwise pulse
destined for \(v\) must come from \(u\). However, \(u\) sends this
pulse only after receiving a counterclockwise pulse from \(v\),
which \(v\) sends only after completing its first receive
(Figure~\ref{fig:binary-order}). Thus \(v\) must complete its first
receive before \(u\) even sends the clockwise pulse. The first pulse received by \(v\) 
must then travel counterclockwise, forcing \(v\) to withdraw.

\paragraph{Claim~\ref{itm:binary-survival} (survival).}
If any candidate uses \(1\), the claim follows immediately from
Claim~\ref{itm:binary-elimination}. Suppose instead that all candidates
use \(0\). Consider the first candidate to complete a receive.
Since every candidate sends counterclockwise only after completing
its first receive, no candidate has yet sent a counterclockwise pulse.
The first pulse consumed by a candidate must therefore travel
clockwise, so this candidate survives.
\end{proof}

\begin{lemma}\label{lem:local-continuation}
If at least one candidate enters the binary test, the test is
\(2\)-balanced and hence composable.
\end{lemma}
\begin{proof}
For each role, Table~\ref{tab:binary-test} prescribes one send and
one receive in each direction, regardless of the outcome of any
\emph{receive either} instruction. Thus each process uses each
port twice, once to send and once to receive, for a total of
two sends and two receives. This establishes balanced communication.
Lemma~\ref{lem:binary-test}(\ref{itm:binary-completion}) guarantees
termination, so the test is \(2\)-balanced.
Composability follows from Theorem~\ref{thm:composition}.
\end{proof}

\section{The Notification Test}\label{sec:notification}

The purpose of the \emph{notification test} is to help a small
candidate that survives a scan determine whether it was already
the only candidate when the scan began.

Recall from Section~\ref{sec:warm-up} that if a small candidate
survives a scan that it entered with at least one other candidate,
then its immediate predecessor in clockwise order at the start of
the scan must have withdrawn during the scan. The idea is to let
this predecessor notify the survivor of its presence.

To this end, every candidate that withdraws during the scan acts
as a \emph{witness} in the subsequent notification test. Consider
the candidates and witnesses in clockwise order, ignoring the relays
between them. The test guarantees that whenever a witness is
immediately followed by a surviving candidate, that candidate
receives a notification. On the other hand, a candidate that
entered the scan alone has no witnesses and receives no notification.
Thus a small survivor can detect solitude by checking whether it
receives a notification.

We implement the notification test using the same communication
instructions as the binary test (Table~\ref{tab:binary-test}),
changing only the returned roles and values.

Each process enters the test with one of three roles:
\begin{itemize}
  \item A \emph{candidate} follows the same instructions as a candidate
  using \(0\) in the binary test. It remains a candidate and returns
  \(\mathit{notified}=\mathrm{true}\) if and only if the first pulse
  it consumes travels counterclockwise.
  \item A \emph{witness} is a process that withdrew during the preceding
  scan. It follows the same instructions as a candidate using \(1\)
  in the binary test and remains withdrawn.
  \item A \emph{relay} is a process that withdrew before the preceding
  scan began. It follows the same instructions as a relay in the
  binary test.
\end{itemize}

We call the candidates and witnesses entering the test the
\emph{participants}, ordered clockwise around the ring, skipping relays.

Table~\ref{tab:notification-test} gives the instructions for each role,
using the same direction and receive conventions as
Table~\ref{tab:binary-test}. Each process follows its column from top
to bottom and returns after completing step~4. A candidate returns
true if \(d=\CCW\) and false if \(d=\CW\).

\begin{table}[ht!]
\centering
\renewcommand{\arraystretch}{1.05}
\noindent\begin{tabular*}{\linewidth}{@{}l@{\extracolsep{\fill}}lll@{}}
\toprule
\textbf{Local step} & \textbf{Witness} & \textbf{Candidate} & \textbf{Relay} \\
\midrule
1 & send \(\CCW\)    & send \(\CW\)                  & \(d\gets\text{receive either}\) \\
2 & receive \(\CCW\) & \(d\gets\text{receive either}\) & send \(d\)                    \\
3 & send \(\CW\)     & send \(\CCW\)                 & receive \(\bar d\)             \\
4 & receive \(\CW\)  & receive \(\bar d\)             & send \(\bar d\)                \\
\midrule
Role after step 4 & relay & candidate & relay \\
Returned \(\mathit{notified}\) & \(\mathrm{false}\) &
  \(\mathrm{true}\) if \(d=\CCW\), else \(\mathrm{false}\) &
  \(\mathrm{false}\) \\
\bottomrule
\end{tabular*}\par
\caption{Local instructions of the notification test.}
\label{tab:notification-test}
\end{table}

\begin{lemma}
\label{lem:notification}
Consider a notification test with at least one candidate.
In every execution, the following hold.
\begin{enumerate}
  \item Every process completes the test, the candidate set is
  unchanged, and each edge carries exactly one pulse in each direction.
  \item If a candidate's preceding participant is a witness, that
  candidate returns \(\mathit{notified}=\mathrm{true}\).
  \item If there is exactly one candidate and no witness, that
  candidate returns \(\mathit{notified}=\mathrm{false}\).
\end{enumerate}
\end{lemma}

\begin{proof}
The notification test uses the same communication instructions as
the binary test, with witnesses and candidates playing the roles of
candidates using \(1\) and \(0\), respectively. As the candidate set remains unchanged by construction, the first claim follows directly from
Lemma~\ref{lem:binary-test}(\ref{itm:binary-completion},~\ref{itm:binary-cost}).

For the remaining two claims, observe that a candidate returns
\(\mathit{notified}=\mathrm{true}\) in the notification test if and
only if it would withdraw in the corresponding binary test.
Both occur exactly when the first pulse it consumes travels
counterclockwise.

For the second claim, suppose that a witness \(u\) immediately
precedes a candidate \(v\) among the participants. In the corresponding
binary test, \(u\) and \(v\) are consecutive candidates using \(1\)
and \(0\), respectively. By
Lemma~\ref{lem:binary-test}(\ref{itm:binary-elimination}), \(v\)
would withdraw and hence returns \(\mathit{notified}=\mathrm{true}\)
in the notification test.

For the third claim, suppose that there is exactly one candidate
and no witnesses. The corresponding binary test has a single
candidate, which must survive by
Lemma~\ref{lem:binary-test}(\ref{itm:binary-survival}).
It therefore returns \(\mathit{notified}=\mathrm{false}\) in the
notification test.
\end{proof}

\begin{lemma}\label{lem:notification-composition}
If at least one candidate enters the notification test, the test is
\(2\)-balanced and hence composable.
\end{lemma}
\begin{proof}
The notification test uses the same communication instructions as
the binary test. Only the returned roles and values differ.
Thus the same argument as in Lemma~\ref{lem:local-continuation}
gives balanced communication with \(b=2\).
Lemma~\ref{lem:notification} guarantees termination, so the
test is \(2\)-balanced. Composability follows from
Theorem~\ref{thm:composition}.
\end{proof}

\section{Comparison Words}\label{sec:inherited-comparison-words}

In this section, we construct the comparison words described in
Section~\ref{sec:warm-up} and bound the number of candidates that survive a scan.

Recall that the stages are indexed by \(h=1,2,4,\ldots\).
At stage \(h\), an identifier \(\id\) is \emph{small} if
\(\id<2^h\), and \emph{large} otherwise. We assign each identifier a binary comparison word \(y_h(\id)\) of length \(10h\). A \emph{scan} consists of one binary test per position of the comparison words, from left to right.

All large candidates use the all-ones word and therefore survive
every binary test by
Lemma~\ref{lem:binary-test}(\ref{itm:binary-elimination}).
Our goal is to construct comparison words for small identifiers
that allow us to eliminate a large fraction of the small candidates in each scan.

\subsection{Construction}

For each small identifier, we first construct a binary word of
length \(5h\), which we call a \emph{raw word}. We then obtain
its comparison word of length \(10h\) by replacing each \(0\)
with \(01\) and each \(1\) with \(10\).

\paragraph{Notation.}
For two binary words \(u\) and \(v\) of equal length, let
\(\operatorname{Ham}(u,v)\) denote their Hamming distance, i.e.,
the number of positions at which they differ.
We write \(w[t]\) for the \(t\)-th bit of \(w\), with positions
numbered starting from \(1\). Juxtaposition denotes concatenation,
and \(w^r\) denotes the concatenation of \(r\) copies of \(w\).

\paragraph{Constructing the raw words.}
At stage \(h\), we assign a raw word \(c_h(\id)\) of length \(5h\)
to each small identifier \(\id\). We require that any two distinct
small identifiers have raw words of Hamming distance greater than
\(h\).

We construct the raw words inductively. At stage \(h=1\), the
only small identifier is \(1\), and we set
\[
    c_1(1)=00000.
\]
Given the raw words at stage \(h\), we construct those at
stage \(2h\) as follows.
\begin{enumerate}
    \item For each identifier that was already small at stage \(h\),
    we concatenate two copies of its previous raw word:
    \[
        c_{2h}(\id)=c_h(\id)c_h(\id),
        \qquad 1\le\id<2^h.
    \]
    \item For the remaining small identifiers
    \(\id=2^h,\ldots,2^{2h}-1\), in increasing order, we choose
    \(c_{2h}(\id)\) to be the lexicographically first binary word
    of length \(10h\) whose Hamming distance from every previously
    assigned raw word at stage \(2h\) is greater than \(2h\).
\end{enumerate}

We use the lexicographic order induced by \(0<1\), so every
process can independently construct the same collection of raw
words. The following lemma shows that a suitable word always exists
in the second step.

\begin{lemma}
\label{lem:raw-word-construction}
For every \(h\in\{1,2,4,\ldots\}\), the construction assigns a
\(5h\)-bit word \(c_h(\id)\) to every positive identifier
\(\id<2^h\). For distinct such identifiers \(\id\) and \(\id'\),
\[
  \operatorname{Ham}(c_h(\id),c_h(\id'))\ge h+1.
\]
\end{lemma}
\begin{proof}
Fix an integer \(s\ge1\) and a binary word of length \(5s\).
Exactly \(\binom{5s}{k}\) words differ from it in \(k\) positions:
choosing those positions determines which bits to flip.
Hence the number of words at distance at most \(s\) is
\[
  V_s=\sum_{k=0}^{s}\binom{5s}{k}.
\]
For \(k\le s\), we have \(1\le2^{s-k}\), so
\[
\begin{aligned}
  V_s
  &\le 2^s\sum_{k=0}^{s}\binom{5s}{k}2^{-k}\\
  &\le 2^s\sum_{k=0}^{5s}\binom{5s}{k}2^{-k}\\
  &=2^s(1+1/2)^{5s}
   =\left(\frac{243}{16}\right)^s
   <2^{4s}.
\end{aligned}
\]
The second inequality adds nonnegative terms. The equality uses
the binomial theorem, and the last inequality uses \(243<256\).
If \(a<2^s\) words have already been assigned, they exclude at most
$aV_s<2^s\,2^{4s}=2^{5s}$ words. There are \(2^{5s}\) words of length \(5s\), so at least one
permissible choice remains.

\paragraph{Induction.} We now prove the lemma by induction on the stages. The base case
\(h=1\) is immediate, since \(1\) is the only small identifier
and \(c_1(1)=00000\).

Suppose that the lemma holds at stage \(h\). At stage \(2h\),
we first assign each previously small identifier two consecutive
copies of its raw word from stage \(h\). This doubles both the
word length and the pairwise Hamming distances. Thus the resulting
words have length \(10h\), and any two of them differ in at least
\(2(h+1)>2h\) positions.

It remains to assign raw words to the identifiers that become small
at stage \(2h\). Since there are fewer than \(2^{2h}\) small
identifiers in total, the counting argument above, applied with
\(s=2h\), guarantees that at each step we can find a word of length
\(10h\) that differs from every previously assigned word in more
than \(2h\) positions. Thus we can complete the construction at
stage \(2h\) while meeting the distance requirement, completing
the induction.
\end{proof}

\paragraph{Comparison words.}
Recall that the binary test forces a candidate using \(0\) to
withdraw if its immediate predecessor uses \(1\). Since this rule
distinguishes \(1,0\) from \(0,1\), we would like to ensure that
for every small identifier \(x\) and every other identifier \(y\),
there is a position where the comparison word for \(x\) has bit \(0\)
and that for \(y\) has bit \(1\).

To achieve this, we define \(\operatorname{Enc}(w)\) by replacing
each \(0\) in \(w\) with \(01\) and each \(1\) with \(10\).
Each position at which two raw words differ now gives rise to two
positions at which their comparison words differ, one with bits
\(1,0\) and the other with bits \(0,1\).

Formally, the comparison word for identifier \(\id\) at stage \(h\)
is defined as
\[
  y_h(\id)=
  \begin{cases}
    \operatorname{Enc}(c_h(\id)), & \id<2^h,\\
    1^{10h}, & \id\ge2^h.
  \end{cases}
\]
Every comparison word has length \(10h\). The comparison word of
each small identifier contains exactly \(5h\) zeros and \(5h\) ones,
while all large identifiers use the all-ones word.

Algorithm~\ref{alg:inherited-comparison-word} summarizes the
construction of \(y_h(\id)\) from \(\id\) and \(h\).
For a small identifier, the algorithm constructs the raw words
for successive values of \(s=1,2,4,\ldots,h\). At each doubling,
it first repeats the raw words of previously small identifiers and
then assigns raw words to the newly small identifiers. Finally,
it applies \(\operatorname{Enc}\) to \(c_h(\id)\) to obtain the
desired comparison word.

\begin{lemma}
\label{lem:inherited-comparison-words}
For every \(h\in\{1,2,4,\ldots\}\), the comparison words satisfy the following requirements:
\begin{enumerate}
  \item \textup{Distance:} For every small positive identifier \(\id\) and every
  distinct positive identifier \(\id'\),
  \[
    \operatorname{Ham}(y_h(\id),y_h(\id'))\ge 2h+2.
  \]
  Moreover, there exist \(h+1\) positions \(t\) such that
  $y_h(\id')[t]=1$ and
    $y_h(\id)[t]=0$.

  \item \textup{Repetition:} If \(\ell\) and \(h\) are powers of two with \(1\le\ell\le h\) and
  \(1\le\id<2^\ell\), then
  \[
    y_h(\id)=y_\ell(\id)^{h/\ell}.
  \]
\end{enumerate}
\end{lemma}
\begin{proof}
By Lemma~\ref{lem:raw-word-construction}, distinct raw words have
distance at least \(h+1\).
If \(\id\) and \(\id'\) are both small, each position at which
their raw words differ gives rise to two positions at which
their comparison words differ. The two resulting pairs
are \(01\) and \(10\), so \(h+1\) positions have a zero for \(\id\)
and a one for \(\id'\). Their comparison words
therefore have distance at least \(2h+2\).
If \(\id'\) is large, its word is all ones. Its distance from
\(y_h(\id)\) is the number of zeros in the small word, namely
\(5h\ge2h+2\). Any \(h+1\) of these zeros give the required positions.

Finally, iterating the doubling rule gives
\(c_h(\id)=c_\ell(\id)^{h/\ell}\) for \(1\le\id<2^\ell\).
Since \(\operatorname{Enc}\) encodes each bit independently,
it preserves concatenation. Thus
\(y_h(\id)=y_\ell(\id)^{h/\ell}\), as claimed.
\end{proof}

\begin{algorithm}[ht!]
\caption{\(\textsc{ComparisonWord}(\id,h)\): compute \(y_h(\id)\)}
\label{alg:inherited-comparison-word}
\begin{algorithmic}[1]
\Require Positive integer \(\id\), \(h\in\{1,2,4,\ldots\}\)
\Ensure The comparison word \(y_h(\id)\) of length \(10h\)
\If{\(\id\ge2^h\)}
  \State \Return \(1^{10h}\)
\EndIf
\State \(s\gets1,\quad c_1(1)\gets00000\)
\While{\(s<h\)}
  \For{\(k=1,\ldots,2^s-1\)}
    \State \(c_{2s}(k)\gets c_s(k)c_s(k)\)
  \EndFor
  \For{\(k=2^s,\ldots,2^{2s}-1\)}
    \For{each \(10s\)-bit word \(z\), in lexicographic order with \(0<1\)}
      \If{\(\operatorname{Ham}(z,c_{2s}(j))>2s\) for every \(j=1,\ldots,k-1\)}
        \State \(c_{2s}(k)\gets z\)
        \State \textbf{break} \Comment{Stop searching for \(c_{2s}(k)\)}
      \EndIf
    \EndFor
  \EndFor
  \State \(s\gets2s\)
\EndWhile
\State \Return \(\operatorname{Enc}(c_h(\id))\)
\end{algorithmic}
\end{algorithm}

\subsection{Withdrawals in one scan}

In the warm-up, we use the fact that any two distinct identifiers
differ in at least one bit position to establish a reduction factor
of \(3/2\) per scan (Lemma~\ref{lem:warm-up-scan}). We now use the
same argument to obtain a reduction factor of \(h+2\), exploiting
the fact that the comparison word of each small identifier differs
from that of every other identifier in at least \(2h+2\) positions.
Since large candidates always use \(1\) and therefore never withdraw,
the reduction applies only to small candidates.

\begin{lemma}
\label{lem:scan-withdrawals}
Consider a scan of the comparison words \(y_h(\id)\).
Let \(m\) be the number of small candidates entering the scan
and \(p\) the number of small candidates surviving it.
If at least two candidates in total survive the scan, then
\[
    m\ge(h+2)p.
\]
\end{lemma}

\begin{proof}
By Lemma~\ref{lem:local-continuation}, we can analyze each binary
test in isolation, since at least one candidate survives each test
by Lemma~\ref{lem:binary-test}(\ref{itm:binary-survival}).

Consider the cyclic list of candidates that survive the entire scan, in
clockwise order. For each consecutive pair of survivors, count the positions at which their
comparison words differ. By Lemma~\ref{lem:inherited-comparison-words},
each of the \(p\) small survivors differs from its predecessor in
at least \(2h+2\) positions. Thus there are at least \((2h+2)p\)
differences in total.

At each bit position, the cyclic list of survivors has equally many
changes from \(1\) to \(0\) and from \(0\) to \(1\). Thus exactly
half of the differences counted above are \(1\)-to-\(0\) changes,
giving at least \((h+1)p\) such changes.

As in the proof of Lemma~\ref{lem:warm-up-scan}, each \(1\)-to-\(0\)
change forces a distinct withdrawal. For completeness, we repeat the proof here. Consider two
consecutive survivors \(u,v\) and a position at which \(u\) has
bit \(1\) and \(v\) has bit \(0\). Among the candidates entering
the corresponding binary test, walk clockwise from \(u\) toward
\(v\). The first candidate using \(0\) is immediately preceded by
a candidate using \(1\), so it withdraws by
Lemma~\ref{lem:binary-test}(\ref{itm:binary-elimination}).
This candidate must be small and must lie strictly between \(u\)
and \(v\), since \(v\) survives the scan.

These withdrawals are distinct because each withdrawing candidate
lies between only one pair of consecutive survivors and can withdraw
at only one bit position. Hence
\[
    m-p\ge(h+1)p,
\]
which implies \(m\ge(h+2)p\).
\end{proof}

Once all remaining candidates are small, each scan either leaves
a single candidate or reduces the number of candidates by a factor
of at least \(h+2\). We next show how the repetition property of
the comparison words allows us to apply this reduction repeatedly
within a single scan at a later stage.

\begin{lemma}
\label{lem:repeated-scans}
Let \(\ell\) and \(h\) be powers of two with \(1\le\ell\le h\).
Suppose that \(m\ge1\) candidates enter a scan at stage \(h\),
all with identifiers below \(2^\ell\). This scan is equivalent
to \(h/\ell\) successive scans of the comparison words at stage
\(\ell\). If \(p\ge2\) candidates survive the entire scan, then
\[
    m\ge(\ell+2)^{h/\ell}p.
\]
\end{lemma}

\begin{proof}
By Lemma~\ref{lem:inherited-comparison-words}, every entering
candidate with identifier \(\id\) satisfies
\[
    y_h(\id)=y_\ell(\id)^{h/\ell}.
\]
Thus scanning the comparison words at stage \(h\) amounts to
scanning the comparison words at stage \(\ell\) a total of
\(h/\ell\) times. The survivors of each scan enter the next scan
as candidates, while all other processes act as relays.
By the composability of the binary test
(Lemma~\ref{lem:local-continuation}), we can analyze these scans
one at a time in isolation.

Since all entering candidates are already small at stage \(\ell\) and
at least \(p\ge2\) candidates survive each of these scans,
Lemma~\ref{lem:scan-withdrawals} implies that each scan reduces
the number of candidates by a factor of at least \(\ell+2\).
Over all \(h/\ell\) scans, the reduction factor is therefore at
least \((\ell+2)^{h/\ell}\), giving the desired bound.
\end{proof}

\section{The Election Algorithm}\label{sec:election}

We now combine the ingredients developed in the preceding sections
into a uniform leader election algorithm for oriented rings.

\subsection{The algorithm}

Each process executes Algorithm~\ref{alg:election} with its own
identifier \(\id\). Initially, every process is a candidate.
The algorithm proceeds in stages, starting with \(h=1\) and
doubling \(h\) after each stage in which the election continues.
Each stage consists of a scan of the comparison words, a notification
test, and a checkpoint.

The variable \(\mathit{role}\) records whether the process is
currently a candidate or a relay. At the beginning of each stage,
the process sets \(\mathit{entered}\) to true if it is a candidate
and to false otherwise. This value remains unchanged throughout
the stage.

The process then computes its comparison word \(y_h(\id)\) using
Algorithm~\ref{alg:inherited-comparison-word} and scans it from
left to right. At each bit position, the call
\(\textsc{BinaryTest}(\mathit{role},b)\) executes the instructions
in Table~\ref{tab:binary-test} and returns the updated role.
A relay ignores the input bit \(b\).

After the scan, the process calls
\(\textsc{Notify}(\mathit{entered},\mathit{role})\) to execute
the notification test in Table~\ref{tab:notification-test}.
Surviving candidates act as candidates, processes that withdrew
during the scan act as witnesses, and all other processes act as
relays. The test returns the Boolean value \(\mathit{notified}\)
without changing \(\mathit{role}\).

Finally, the process sets \(\mathit{elect}\) to true if it is a
small surviving candidate that received no notification and to
false otherwise. We call such a candidate \emph{electing} and
every other surviving candidate \emph{continuing}.
The process then calls
\(\textsc{Checkpoint}(\mathit{role},\mathit{elect})\) to execute
the instructions in Table~\ref{tab:checkpoint}. The checkpoint
either halts the process as \leader\ or \nonleader, or returns
with its role unchanged, in which case the process doubles \(h\)
and proceeds to the next stage.

\begin{algorithm}[ht!]
\caption{Uniform leader election at the process with identifier \(\id\)}
\label{alg:election}
\begin{algorithmic}[1]
\Statex \textbf{Boolean variables:} \(\mathit{entered},
    \mathit{notified},\mathit{elect}\)
\State \(\mathit{role}\gets\textsc{candidate}\)
\State \(h\gets1\)
\Loop
  \State \(\mathit{entered}\gets(\mathit{role}=\textsc{candidate})\)
  \State \(w\gets\Call{ComparisonWord}{\id,h}\)
    \Comment{Construct the comparison word}
  \For{\(t=1,\ldots,10h\)} \Comment{Scan the comparison word}
    \State \(\mathit{role}\gets
      \Call{BinaryTest}{\mathit{role},w[t]}\)
  \EndFor
  \State \(\mathit{notified}\gets
    \Call{Notify}{\mathit{entered},\mathit{role}}\)
    \label{line:election-notify}
    \Comment{Detect solitude}
  \State \(\mathit{elect}\gets(\mathit{role}=\textsc{candidate})
    \land(\id<2^h)\land\neg\mathit{notified}\)
  \State \(\Call{Checkpoint}{\mathit{role},\mathit{elect}}\)
    \Comment{Returns or halts}
  \State \(h\gets2h\)
    \Comment{Proceed to the next stage}
\EndLoop
\end{algorithmic}
\end{algorithm}

\subsection{Detecting solitude and the checkpoint}\label{sec:solitude-checkpoint}

After the scan, Algorithm~\ref{alg:election} uses the notification
test of Section~\ref{sec:notification}
(Table~\ref{tab:notification-test}) to detect solitude.
Its participants are exactly the candidates that entered the scan;
those who withdrew act as witnesses, and the survivors remain
candidates. We show that a small survivor is not notified if and only if it was the sole candidate entering the scan.

\begin{lemma}\label{lem:solitude}
Consider an execution of a scan followed by the
notification test in line~\ref{line:election-notify} of
Algorithm~\ref{alg:election}, with at least one entering candidate.
A small surviving candidate returns
\(\mathit{notified}=\mathrm{false}\) if and only if it was the
sole candidate entering the scan.
\end{lemma}
\begin{proof}
By Lemma~\ref{lem:local-continuation}, we can analyze each binary
test in isolation. Each test preserves at least one candidate
by Lemma~\ref{lem:binary-test}(\ref{itm:binary-survival}).
Thus at least one candidate enters the notification test, which
we can also analyze in isolation by
Lemma~\ref{lem:notification-composition}.

Let \(v\) be a small survivor. Suppose another candidate entered
the scan, and let \(u\ne v\) be the candidate immediately preceding
\(v\) in clockwise order at that entry.
If \(u\) also survived, it would precede \(v\) in every binary test:
all processes strictly between them were already relays.
Lemma~\ref{lem:inherited-comparison-words} gives a position at
which \(u\)'s word uses \(1\) and \(v\)'s uses \(0\).
Lemma~\ref{lem:binary-test}(\ref{itm:binary-elimination}) would then force \(v\) to
withdraw, a contradiction.
Hence \(u\) withdrew during the scan. It is a witness in the
notification test and immediately precedes \(v\) among its
participants. Lemma~\ref{lem:notification} therefore makes \(v\)
return \(\mathit{notified}=\mathrm{true}\).

Conversely, a sole entering candidate survives every binary test
by Lemma~\ref{lem:binary-test}(\ref{itm:binary-survival}). No candidate withdraws, so
the notification test has exactly one candidate and no witnesses.
Lemma~\ref{lem:notification} makes that candidate return
\(\mathit{notified}=\mathrm{false}\).
\end{proof}

By Lemma~\ref{lem:solitude}, an electing candidate was alone at
the start of the scan, so all other processes enter the checkpoint
as relays. If no candidate is electing, all candidates continue.
The two kinds of candidate therefore cannot coexist at a checkpoint.

The call \(\textsc{Checkpoint}(\mathit{role},\mathit{elect})\)
executes Table~\ref{tab:checkpoint}. A continuing candidate sends
\(\CCW\). An electing candidate sends \(\CW\) to announce the
election. A relay forwards the pulse it consumes in the same
direction. It halts as \nonleader\ in that forwarding step if the
pulse travels \(\CW\).

\begin{table}[ht!]
\centering
\renewcommand{\arraystretch}{1.05}
\noindent\begin{tabular*}{\linewidth}{@{}l@{\extracolsep{\fill}}lll@{}}
\toprule
\textbf{Local step} & \textbf{Continuing candidate} &
  \textbf{Electing candidate} & \textbf{Relay} \\
\midrule
1 & send \(\CCW\)    & send \(\CW\)    & \(d\gets\text{receive either}\) \\
2 & receive \(\CCW\) & receive \(\CW\) & send \(d\) \\
\midrule
Outcome at step 2 & return & halt as \leader &
  halt as \nonleader\ if \(d=\CW\) \\
& & & return if \(d=\CCW\) \\
\bottomrule
\end{tabular*}\par
\caption{Local instructions of the checkpoint.}
\label{tab:checkpoint}
\end{table}

\begin{lemma}\label{lem:checkpoint}
Consider an execution of the checkpoint with at least one
candidate. Suppose that either all candidates are continuing or
there is exactly one candidate and it is electing.
In the first case, every process returns from the checkpoint with
its role unchanged. In the second case, every relay halts as
\nonleader, and the sole candidate halts as \leader\ after all
other processes have halted.
In both cases, exactly one pulse crosses each edge, and each process
consumes the only pulse addressed to it before returning or halting.
\end{lemma}
\begin{proof}
According to Table~\ref{tab:checkpoint}, each candidate sends
one pulse and then waits for a pulse traveling in the same direction.
Each relay simply forwards the first pulse it receives in its
original direction.

In the first case, every candidate sends a counterclockwise pulse.
Each such pulse travels counterclockwise through the intervening
relays until it reaches the next candidate, which consumes it.
If there is only one candidate, its pulse travels around the entire
ring and returns to it. Thus every candidate receives a counterclockwise
pulse, every relay forwards one, and all processes return from the
checkpoint.

In the second case, the sole candidate sends a clockwise pulse.
This pulse travels once around the ring, with each relay forwarding
it and halting as \nonleader\ in the same step. By the time the
pulse returns to the candidate, every other process has therefore
halted. The candidate then halts as \leader.

In both cases, exactly one pulse crosses each edge, and each process
consumes the only pulse addressed to it before returning or halting.
\end{proof}

\begin{lemma}\label{lem:checkpoint-composition}
Under either role assignment in Lemma~\ref{lem:checkpoint}, the
checkpoint is \(1\)-balanced and hence composable.
\end{lemma}
\begin{proof}
In Table~\ref{tab:checkpoint}, each candidate sends one pulse and
then consumes one traveling in the same direction. Each relay
consumes one pulse and forwards it in its direction of travel.
In either direction, sending and receiving use opposite ports.
Thus each process uses each port once, with one send and one receive
in total. Lemma~\ref{lem:checkpoint} guarantees termination,
so the checkpoint is \(1\)-balanced. Composability follows from
Theorem~\ref{thm:composition}.
\end{proof}

\subsection{Correctness and termination}\label{sec:election-correctness}

We first show that each stage either preserves at least one candidate
or ends the election correctly. We then bound the number of stages
needed to complete the election.

\begin{lemma}\label{lem:stage-execution}
In every execution, all processes complete every stage that the
algorithm reaches. At the end of each such stage, either all
processes proceed to the next stage with at least one candidate
remaining, or the election terminates quiescently with exactly
one leader, who halts last.
\end{lemma}

\begin{proof}
Initially, every process is a candidate. Consider a stage that
begins with at least one candidate. By the composability of the
binary and notification tests
(Lemmas~\ref{lem:local-continuation}
and~\ref{lem:notification-composition}), we can analyze each test
in isolation. The scan finishes with at least one surviving candidate
by Lemma~\ref{lem:binary-test}, and the notification test finishes
without changing the candidate set by Lemma~\ref{lem:notification}.

By Lemma~\ref{lem:solitude}, an electing candidate must be the sole
survivor. Thus the checkpoint satisfies one of the two cases in
Lemma~\ref{lem:checkpoint} and is composable by
Lemma~\ref{lem:checkpoint-composition}.

By Lemma~\ref{lem:checkpoint}, if all candidates are continuing,
every process proceeds to the next stage with its role unchanged.
Since at least one candidate remains, composability allows us to
repeat the same argument for the next stage. Otherwise, the sole
candidate halts as \leader\ after all other processes have halted
as \nonleader. The termination is quiescent because each process
has consumed all pulses addressed to it, both during the checkpoint
itself and, by composability, during all preceding procedures.
\end{proof}

For the termination analysis, let $L=\lceil\log(M+1)\rceil$, an upper bound on the bit length of every identifier, and let \(\ell\) be the
smallest power of two at least \(L\). Then
\(L\le\ell<2L\), and every identifier is below \(2^\ell\).

At stage \(\ell\), all candidates are small. By Lemma~\ref{lem:scan-withdrawals},
each scan of their words at stage \(\ell\) either leaves one candidate or reduces
the number of candidates by a factor of at least \(\ell+2\). Starting with at
most \(n\) candidates, it therefore suffices to take \(R\) scans, where \(R\) is
the least positive integer such that \((\ell+2)^R\ge n\).

A single scan at stage \(h\ge\ell\) consists of \(h/\ell\) scans of the words
from stage \(\ell\) (Lemma~\ref{lem:repeated-scans}). We take \(H\) to be the
first stage that contains at least \(R\) such scans. Thus
\[
  R=\max\!\left\{1,
       \left\lceil\frac{\log n}{\log(\ell+2)}\right\rceil\right\},
  \qquad
  H=\min\{h\in\{1,2,4,\ldots\}:h\ge\ell R\}.
\]
Thus \((\ell+2)^R\ge n\), \(H/\ell\ge R\), and
\(H<2\ell R\).

\begin{lemma}\label{lem:terminal-stage}
Every execution of Algorithm~\ref{alg:election} terminates
by the checkpoint of stage \(2H\).
\end{lemma}
\begin{proof}
By Lemma~\ref{lem:stage-execution}, the algorithm either terminates
earlier or reaches stage \(H\) with a nonempty candidate set.
Every candidate then has identifier below \(2^\ell\), and
\(\ell\le H\).
If \(p\ge2\) candidates survived its scan, Lemma~\ref{lem:repeated-scans}
would give, for the number \(m\le n\) entering that scan,
\[
  n\ge m\ge(\ell+2)^{H/\ell}p
    \ge2(\ell+2)^R\ge2n,
\]
a contradiction. At least one candidate survives, so exactly
one remains.

This candidate is small at stage \(H\). If it entered the stage
alone, Lemma~\ref{lem:solitude} makes it electing, and its checkpoint
terminates the election. Otherwise it is notified and continues.
Stage \(2H\) then starts with this same sole candidate, which is
still small. It survives the scan, is unnotified, and announces
its election at that checkpoint.
\end{proof}

An immediate application of our composability criterion is that
the entire leader election algorithm is itself composable.
For example, we can use our algorithm to elect a leader and then
immediately run the algorithm simulator of
Chalopin et al.~\cite{counting}, which requires a designated leader.

\begin{corollary}[Composability of the election]
\label{cor:election-composition}
Algorithm~\ref{alg:election} is composable.
\end{corollary}

\begin{proof}
Fix the ring and its identifiers. By Lemma~\ref{lem:composition-closure}
and the proof of Lemma~\ref{lem:stage-execution}, each stage is composable.
We prove by backward induction on \(h=2H,H,\ldots,1\) that the election
starting at stage \(h\) is composable for every reachable input to that
stage. At stage \(2H\), the checkpoint ends the election by
Lemma~\ref{lem:terminal-stage}. At any earlier stage, either all
processes finish the election or all proceed to stage \(2h\)
(Lemma~\ref{lem:stage-execution}). In the latter case the induction
hypothesis applies to every possible input to stage \(2h\).
Lemma~\ref{lem:composition-closure} therefore gives the claim, and
taking \(h=1\) proves the corollary.
\end{proof}

\section{Communication Cost}\label{sec:cost}

Having established the correctness and termination of our algorithm,
we now count the number of pulses sent. Each pulse costs one bit.

\begin{lemma}\label{lem:final-cost}
Every completed stage \(h\) sends exactly \(20h+3\) pulses across
each edge. Over the entire election, the number of pulses sent across
each edge is at most
  \(368L\left(1+\frac{\log n}{\log(L+2)}\right)\).
\end{lemma}

\begin{proof}
A stage $h$ has \(10h\) binary tests. Each sends one pulse in each
direction on each edge by Lemma~\ref{lem:binary-test}(\ref{itm:binary-cost}).
The notification test sends two more pulses on each edge by
Lemma~\ref{lem:notification}, and the checkpoint sends one by
Lemma~\ref{lem:checkpoint}. Hence the number of pulses sent across each edge in stage $h$ is
\begin{equation*}
  \underbrace{10h\cdot2}_{\text{binary tests}}
  +\underbrace{2}_{\text{notification}}
  +\underbrace{1}_{\text{checkpoint}}
  =20h+3.
\end{equation*}
By Lemma~\ref{lem:terminal-stage}, the last stage is at most
\(2H\). Since \(20h+3\le23h\) for \(h\ge1\), the total number of pulses sent across each edge
is at most
\[
  \sum_{\substack{h=1,2,4,\ldots\\h\le2H}}(20h+3)
  \le23(1+2+\cdots+2H)
  =23(4H-1)<92H.
\]
The choice of \(H\) satisfies \(H<2\ell R<4LR\).
Moreover,
\[
  R\le1+\frac{\log n}{\log(\ell+2)}
   \le1+\frac{\log n}{\log(L+2)}.
\]
Combining these bounds gives at most
\(368L\left(1+\frac{\log n}{\log(L+2)}\right)\) pulses per edge.
\end{proof}

\begin{upperagain}[Upper bound, restated]
\upperstatement
\end{upperagain}
\begin{proof}
We use Algorithm~\ref{alg:election} from Section~\ref{sec:election}.
By Lemma~\ref{lem:terminal-stage}, the election terminates by the
checkpoint of stage \(2H\). Lemma~\ref{lem:stage-execution} then
guarantees that exactly one leader is elected, that the election
terminates quiescently, and that the leader is the last process
to halt.

To see that the algorithm is deterministic and uniform, observe
that Lemma~\ref{lem:raw-word-construction} guarantees that the
search for each raw word in Algorithm~\ref{alg:inherited-comparison-word}
always succeeds. Thus each process can compute its comparison word
deterministically in finitely many local steps, using only its
identifier and the current stage parameter \(h\). All other local
computations are also deterministic and require only information
available locally. In particular, the processes need no knowledge
of \(n\) or \(M\), or of any upper bound on these quantities.

Finally, substituting \(L=\Theta(\log M)\) and
\(\log(L+2)=\Theta(\log\log M)\) into the bound of
Lemma~\ref{lem:final-cost} gives the claimed upper bound on the
number of pulses sent across each edge. Summing over all \(n\)
edges of the ring gives the claimed bound on the total number
of pulses sent. Since each pulse is the single bit \(1\), these are
also the claimed bit complexity upper bounds.
\end{proof}

\section{The Lower Bound}\label{sec:lb-bits}

In this section, we prove Theorem~\ref{thm:lb-bits}.
The solitude pattern argument in Section~\ref{sec:overview-lb}
already gives the desired lower bound for \(n\le(\log M)^4\).
For larger rings, we use a variant of this argument to merge
short paths into longer ones repeatedly.

Fix a deterministic leader election algorithm as in
Theorem~\ref{thm:lb-bits}. Since the lower bound is asymptotic in
\(M\), in the proof we may freely assume that \(M\) exceeds a sufficiently
large universal constant, while allowing any \(1\le n\le M\).

In the lower bound proof, we wake up all processes simultaneously and deliver messages
one at a time, letting all processes finish their local steps
before each delivery. We can stop once the processes have sent
the claimed number of bits and at least one process is still
undecided, since any such \emph{finite execution prefix} can be
extended to a complete execution.

\subsection{Prepared paths and the merging lemma}\label{sec:bits-paths}

A \emph{prepared path} of size \(s\) consists of \(s\) processes
with distinct identifiers from \([M]\), listed in clockwise order,
together with a finite execution prefix called its \emph{prepared
execution}. All processes on the path wake up simultaneously.
We then deliver messages only on the \(s-1\) internal edges of
the path. Any message sent out of either end stays in transit.

Suppose we concatenate several such paths with pairwise disjoint
sets of identifiers or arrange them on a ring. We can replay
their prepared executions simply by delaying all messages on
the newly added edges. Each process sees exactly the same
sequence of deliveries as in the prepared execution of its path.

\begin{lemma}\label{lem:bits-consistency}
Consider any nonempty collection of prepared paths with pairwise
disjoint sets of identifiers. At most one process decides \leader\
in their prepared executions. If no process decides \leader, then
at least one process is still undecided.
\end{lemma}
\begin{proof}
Form a ring using just these paths and replay their prepared
executions. Since the algorithm is correct for every ring size,
every continuation must elect exactly one leader. As decisions
are irrevocable, at most one process can have already decided
\leader. If no process has decided \leader, then the eventual leader
must still be undecided.
\end{proof}

For the rest of this section, let
\[
  t=\left\lfloor\frac{\log M}{32}\right\rfloor
  \qquad\text{and}\qquad q=8t.
\]
The merging lemma shows how to merge \(q\) prepared paths into
one while forcing \(\Omega(t)\) additional bits per process on
average. The parameter \(t\) also serves as the threshold in
the definition of a \emph{light} position introduced in
Section~\ref{sec:overview-lb}.

\begin{lemma}[Merging]\label{lem:bits-merge}
Let \(4\le s\le M^{1/4}\). From any collection of at least
\(\sqrt M\) prepared paths of size \(s\) with pairwise disjoint
sets of identifiers, we can choose \(q\) paths and concatenate
them in some order to form a prepared path of size \(qs\).
After replaying the prepared executions of the \(q\) chosen
paths, we can deliver at least \(qst/16\) additional bits
without delivering any message across either end of the new path.
\end{lemma}

\subsection{Proof of the lower bound}\label{sec:bits-iteration}

We now use the merging lemma to prove Theorem~\ref{thm:lb-bits}, deferring the proof of the lemma to Section~\ref{sec:bits-merge-proof}. 

\begin{loweragain}[Lower bound, restated]
\lowerstatement
\end{loweragain}
\begin{proof}
For \(n\le(\log M)^4\), the result follows from
Lemma~\ref{lem:small-rings}, since \(\log n/\log\log M\le 4\).
Suppose now that \(n>(\log M)^4\).

\paragraph{Building long paths.}
We start with \(\lfloor M/4\rfloor\) disjoint paths of four
processes each, leaving at most three identifiers unused.
These are the paths of level~\(0\). In their prepared executions,
the processes wake up but no messages are delivered.

To construct the paths of level~\(j+1\), we use Lemma~\ref{lem:bits-merge} to
merge \(q\) paths of level~\(j\) into one path of level~\(j+1\).
We repeat this step until fewer than \(\sqrt M\) paths of
level~\(j\) remain, and discard those remaining paths.
Each path of level~\(j\) thus has size \(4q^j\). Since each
merge adds at least \(t/16\) bits per process on average, it
follows by induction that the prepared execution of every path
of level~\(j\) delivers at least \(jt/16\) bits per process on
average.

We stop at the largest level \(r\) for which \(4q^r\le n^{1/4}\).
This choice gives us many levels while keeping the number of
discarded identifiers small. Indeed, \(4q\le\log M<n^{1/4}\),
so \(r\ge1\).
Since \(4q^r\le n^{1/4}<4q^{r+1}\) and
\(\log q=\Theta(\log\log M)\), we have
\[
  r=\Theta\!\left(\frac{\log n}{\log\log M}\right).
\]
Every path has size at most \(n^{1/4}\le M^{1/4}\), as required
by Lemma~\ref{lem:bits-merge}. At each level, we discard fewer
than \(\sqrt M\) paths and hence fewer than \(M^{3/4}\)
identifiers. As \(r=O(\log M)\), the paths of level~\(r\)
together contain \(M-O(M^{3/4}\log M)=M-o(M)\) identifiers.

\paragraph{Filling the ring.}
By Lemma~\ref{lem:bits-consistency}, at most one path of level~\(r\)
contains a process that has decided \leader. We set aside this
path if it exists. The remaining paths still contain
\(M-o(M)\ge n/2\) processes. We choose whole paths one at a time
until they contain at least \(n/2\) processes. Since the last path
adds at most \(n^{1/4}\) processes, the chosen paths together
contain at most \(n/2+n^{1/4}\le n\) processes.

We arrange the chosen paths on a ring and fill the remaining
positions with distinct unused identifiers from \([M]\).
We wake up all \(n\) processes simultaneously and replay the
prepared executions of the chosen paths, delaying all other
messages. No process on these paths has decided \leader.
Applying Lemma~\ref{lem:bits-consistency} to the chosen paths
alone, we conclude that at least one of their processes is still
undecided.

By this time, the number of bits delivered on the chosen paths
is at least
\[
  \frac n2\cdot\frac{rt}{16}
  =\Omega\!\left(n\log M\cdot\frac{\log n}{\log\log M}\right).
\]
At least as many bits have been sent. Since
\(\log n/\log\log M>4\), this proves the theorem.
\end{proof}

\paragraph{A stronger guarantee.}
Theorem~\ref{thm:lb-bits} gives a lower bound on the number of
bits sent by the time the last process decides, which may be
long after a leader has been elected. In the proof above, all
processes wake up simultaneously. By delaying the wake-up of
at most one process, we can force the same lower bound
\emph{before any process decides \leader}.

For small rings, Lemma~\ref{lem:small-rings} already gives the
bound before any process decides. For large rings, no process
on the chosen paths decides \leader\ during the replay. The
remaining processes receive no messages, so they can decide
\leader\ only at wake-up.

There is at most one identifier \(x\in[M]\) for which a process
decides \leader\ at wake-up, since two such identifiers would
give two leaders on a ring of size two. If such an \(x\) exists, then
it cannot occur on the chosen paths. For \(n<M\), we simply
omit \(x\) when filling the ring. For \(n=M\), we delay the
wake-up of the process with identifier \(x\) until the replay
is complete. Neither change affects the execution on the
chosen paths.

\subsection{Proof of the merging lemma}\label{sec:bits-merge-proof}

We now give the full proof of Lemma~\ref{lem:bits-merge},
following the outline in Section~\ref{sec:overview-lb}.

\begin{proof}[Proof of Lemma~\ref{lem:bits-merge}]
Let \(a\ge\sqrt M\) be the number of given prepared paths. We divide them
into two groups \(X\) and \(Y\) of sizes \(\lfloor a/2\rfloor\)
and \(\lceil a/2\rceil\). We consider only pairs with one path
from each group.

\paragraph{Step 1: Experiments on pairs of paths.}
For each \(A=(a_1,\ldots,a_s)\in X\) and
\(B=(b_1,\ldots,b_s)\in Y\), we run the following
\emph{experiment}. We form the ring \(AB\) by joining \(a_s\)
to \(b_1\) and \(b_s\) to \(a_1\) and replay the prepared
executions of \(A\) and \(B\). We call each bit delivered from
this point on a \emph{new} bit, even if it was sent earlier.

For \(1\le i<s\), we say that position \(i\) is \emph{light}
if fewer than \(t\) new bits have been delivered on the two
edges \((a_i,a_{i+1})\) and \((b_i,b_{i+1})\) combined.

We now continue the execution on the entire ring \(AB\),
allowing message deliveries on all edges, including the two
edges joining \(A\) and \(B\). We stop as soon as a process
decides \leader\ or only one light position remains, whichever
comes first. If a process has already decided \leader, we stop
immediately. The experiment must stop, since the algorithm
is correct on the ring \(AB\).

Initially, all \(s-1\) positions are light. Since each delivery
affects at most one position, at least one light position
remains when we stop.

We choose a light position \(i\) and cut both paths after their
\(i\)-th process. Write \(L(A)=(a_1,\ldots,a_i)\) and
\(R(A)=(a_{i+1},\ldots,a_s)\), and define \(L(B)\) and \(R(B)\)
analogously. We call the cuts in \(A\) and \(B\) the \(X\)-cut
and the \(Y\)-cut, respectively. They divide the ring into two
\emph{pieces} of \(s\) processes each, \(R(A)L(B)\) and \(R(B)L(A)\), see Figure~\ref{fig:bits-cuts}.

\begin{figure}[htbp]
\centering
\definecolor{first}{RGB}{30,73,112}
\definecolor{second}{RGB}{132,56,23}
\definecolor{cut}{RGB}{131,31,44}
\tikzset{point/.style={circle,draw=black,fill=white,inner sep=0pt,minimum size=5.5pt,line width=.65pt},
   split/.style={dashed,draw=cut,line width=1.05pt}}
\begin{tikzpicture}[x=1.6cm,y=1cm,font=\small]
  \fill[first!7,rounded corners=3pt] (1.62,.96) rectangle (5.66,2.06);
  \fill[first!7,rounded corners=3pt] (3.62,-.59) rectangle (5.66,.54);
  \fill[second!8,rounded corners=3pt] (-.66,.96) rectangle (1.38,2.06);
  \fill[second!8,rounded corners=3pt] (-.66,-.59) rectangle (3.38,.54);
  \draw[line width=1.1pt,first] (1.5,1.5)--(5,1.5)
      .. controls (5.84,1.5) and (5.84,0) .. (5,0)--(3.5,0);
  \draw[line width=1.1pt,second] (3.5,0)--(0,0)
      .. controls (-.84,0) and (-.84,1.5) .. (0,1.5)--(1.5,1.5);
  \foreach \i in {1,...,6}{
    \node[point,label=above:{\(a_{\i}\)}] at (\i-1,1.5) {};
    \node[point,label=below:{\(b_{\i}\)}] at (6-\i,0) {};
  }
  \draw[split] (1.5,.91)--(1.5,2.11) node[above] {\(X\)-cut};
  \draw[split] (3.5,.59)--(3.5,-.64) node[below] {\(Y\)-cut};
  \node[second] at (.55,.75) {\(R(B)L(A)\)};
  \node[first] at (4.45,.75) {\(R(A)L(B)\)};
  \draw[first,line width=1.1pt,-{Stealth[length=3mm,width=2.5mm]}]
    (2.13,1.5)--(2.61,1.5);
  \node[black,below=2.5pt] at (2.5,1.5) {\(\CW\)};
\end{tikzpicture}
\caption{Cutting the ring \(AB\) at position \(i=2\) for \(s=6\).
In clockwise order, one piece runs from \(a_3\) to \(b_2\)
and the other from \(b_3\) to \(a_2\).}
\label{fig:bits-cuts}
\end{figure}
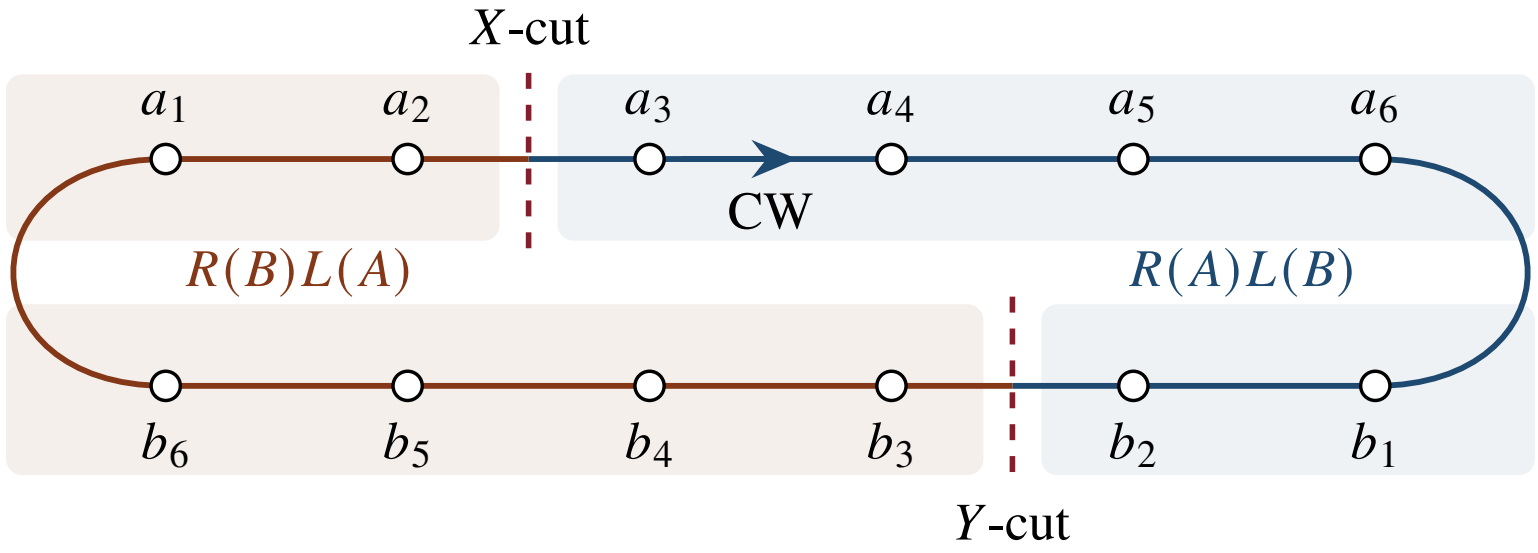

The stopping rule gives us two useful properties. First, fewer
than \(t\) new bits cross the two cuts in total. Second, if no
leader has been elected, \(i\) is the only light position.
Each of the other \(s-2\) positions then accounts for at least
\(t\) new bits, all delivered on edges internal to the two
pieces. Together, the pieces therefore account for at least
\[
  (s-2)t\ge st/2
\]
new bits of internal communication, since \(s\ge4\).

\paragraph{Step 2: Finding a sequence of paths with a common record.}
The \emph{cut record} of an experiment lists, in chronological
order, the messages delivered across the two cuts after the
prepared executions. For each message, we record its contents,
its direction of travel, and whether it crossed the \(X\)-cut
or the \(Y\)-cut. The cut position \(i\) and the cut record
together define the \emph{color} of \(AB\).

As in the proof of Lemma~\ref{lem:small-rings}, we use three bits
per delivered bit to encode its value, its direction of travel,
and whether it ends a message. We use one additional bit to
specify which cut it crosses. Thus, there are at most
\(2^{4k}=16^k\) possible records of \(k\) delivered bits.
Since fewer than \(t\) new bits cross the two cuts combined,
the number of possible records is at most
\(\sum_{k=0}^{t-1}16^k<16^t\).
There are fewer than \(s\) choices for the cut position \(i\),
so the number of colors is at most
\[
  s\,16^t\le M^{1/4}M^{1/8}=M^{3/8}.
\]

We now show that there are \(q\) distinct paths
\(P_1,\ldots,P_q\), alternating between \(X\) and \(Y\),
such that all consecutive pairs have the same color.

By the pigeonhole principle, some color occurs on at least
\[
  \frac{|X|\,|Y|}{M^{3/8}}
  =\frac{\lfloor a^2/4\rfloor}{M^{3/8}}
  \ge\frac{a^2}{5M^{3/8}}
  \ge\frac{aM^{1/8}}{5}
\]
pairs, where the last inequality follows from \(a\ge\sqrt M\).
Since \(q=O(\log M)\), we have \(M^{1/8}/5>q\) for sufficiently
large \(M\). Thus, more than \(aq\) pairs have this color.

Form a bipartite graph on \(X\cup Y\) whose edges are precisely
the pairs of this color. Repeatedly delete any vertex of degree
less than \(q\). Since there are \(a\) vertices, we delete fewer
than \(aq\) edges in total. Hence we are left with a nonempty
graph of minimum degree at least \(q\).

Starting at any remaining vertex and repeatedly choosing an
unvisited neighbor, we obtain the desired sequence of \(q\)
distinct paths. This is always possible because each vertex has
at least \(q\) neighbors and we have visited fewer than \(q\)
vertices so far.

All consecutive pairs therefore have the same cut position and
the same cut record. For each \(1<k<q\), the path \(P_k\)
appears in two experiments, one with \(P_{k-1}\) and the other
with \(P_{k+1}\). The cut in \(P_k\) is the \(X\)-cut in both
experiments if \(P_k\in X\), and the \(Y\)-cut in both otherwise.
Thus, the two experiments agree on the entire sequence of
messages delivered across this cut, including their contents
and directions of travel.

\paragraph{Step 3: Replaying the common record.}
We now show how to merge the \(q\) prepared paths found in
Step~2 into a single prepared path. The idea is to replay the
common cut record along the concatenated path \(P_1\cdots P_q\),
much as we replayed a common solitude pattern on a ring in
the proof of Lemma~\ref{lem:small-rings}.

There are two key differences. First, the role of an individual
process is now played by an entire piece between two consecutive
cuts. Different pieces may behave very differently internally,
but to replay their executions together, we only need them to
agree on the messages delivered across their common cut.
Second, we are constructing a path and not a cycle, so a piece at either end
may lack a neighbor needed for the replay. We will show that
the effect of a missing neighbor can propagate inward by at
most one piece per message in the common record.

We concatenate \(P_1,\ldots,P_q\) in this order and replay their
prepared executions. For each \(1\le k<q\), the part of the
resulting path between the cuts in \(P_k\) and \(P_{k+1}\) is
\[
  C_k=R(P_k)L(P_{k+1}).
\]
This is precisely one of the two pieces in the experiment
on \(P_k\) and \(P_{k+1}\). Our goal is to replay within
\(C_k\) what happened to its processes in that experiment.
The two end segments \(L(P_1)\) and \(R(P_q)\) do not
participate in the replay and receive no further messages.

Initially, all \(q-1\) pieces \(C_1,\ldots,C_{q-1}\)
participate in the replay. We go through the common cut
record one message at a time. Before replaying each message,
we resume the experiment of each participating piece from
where we left off and perform all internal deliveries that
precede this message, in their original order. Since none of
these deliveries crosses a cut, we can do this independently
for each piece.

Suppose, for example, that the next entry in the common
record is \((m,X\text{-cut},\CW)\), meaning that message
\(m\) crosses the \(X\)-cut clockwise. We deliver \(m\)
clockwise across every \(X\)-cut that has a participating
piece on each side (Figure~\ref{fig:bits-chain}).

To see why this is possible, consider the cut in \(P_k\in X\).
The piece \(C_{k-1}\) to its left follows the experiment on
\(P_{k-1}\) and \(P_k\), while the piece \(C_k\) to its right
follows the experiment on \(P_k\) and \(P_{k+1}\). By Step~2,
the two experiments agree on every delivery across this cut.
Thus, the message \(m\) that is now first in the outgoing
channel of \(C_{k-1}\) is exactly the message that \(C_k\)
expects to receive. The same argument applies to counterclockwise messages and
to deliveries across \(Y\)-cuts.

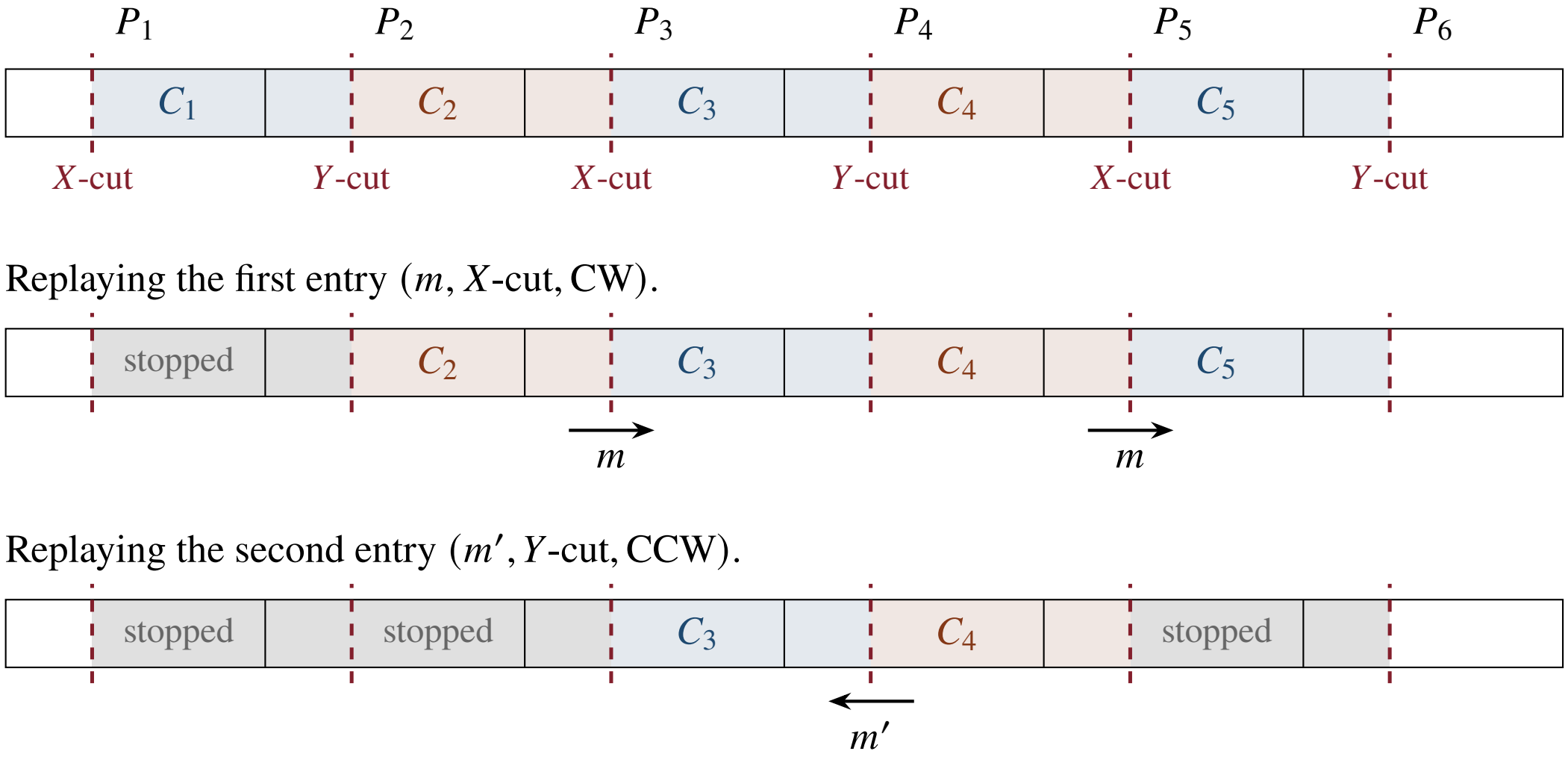
\begin{figure}[htbp]
\centering
\definecolor{first}{RGB}{30,73,112}
\definecolor{second}{RGB}{132,56,23}
\definecolor{cut}{RGB}{131,31,44}
\tikzset{split/.style={dashed,draw=cut,line width=.95pt},
   go/.style={-{Stealth[length=2mm]},thick}}
\begin{tikzpicture}[x=2.3cm,y=1cm,font=\small]
  \foreach \k/\c in {1/first,2/second,3/first,4/second,5/first}{
    \fill[\c!12] (\k-.667,0) rectangle (\k+.333,.6);
    \node[\c] at (\k-.333,.3) {\(C_{\k}\)};
  }
  \draw (0,0) rectangle (6,.6);
  \foreach \k in {1,...,5} \draw (\k,0)--(\k,.6);
  \foreach \k in {1,...,6} \node at (\k-.5,1) {\(P_{\k}\)};
  \foreach \k/\l in {1/X,2/Y,3/X,4/Y,5/X,6/Y}{
    \draw[split] (\k-.667,-.14)--(\k-.667,.74);
    \node[below,cut] at (\k-.667,-.12) {\footnotesize\(\l\)-cut};
  }
  \begin{scope}[yshift=-2.3cm]
    \node[anchor=west] at (-.06,1.02)
      {Replaying the first entry \((m,X\text{-cut},\CW)\).};
    \fill[black!12] (.333,0) rectangle (1.333,.6);
    \node[black!60] at (.667,.3) {\footnotesize stopped};
    \foreach \k/\c in {2/second,3/first,4/second,5/first}{
      \fill[\c!12] (\k-.667,0) rectangle (\k+.333,.6);
      \node[\c] at (\k-.333,.3) {\(C_{\k}\)};
    }
    \draw (0,0) rectangle (6,.6);
    \foreach \k in {1,...,5} \draw (\k,0)--(\k,.6);
    \foreach \k in {1,...,6} \draw[split] (\k-.667,-.14)--(\k-.667,.74);
    \foreach \k in {3,5} \draw[go] (\k-.83,-.3)--(\k-.5,-.3)
      node[midway,below=1pt] {\(m\)};
  \end{scope}
  \begin{scope}[yshift=-4.7cm]
    \node[anchor=west] at (-.06,1.02)
      {Replaying the second entry \((m',Y\text{-cut},\CCW)\).};
    \fill[black!12] (.333,0) rectangle (2.333,.6);
    \fill[black!12] (4.333,0) rectangle (5.333,.6);
    \foreach \x in {.667,1.667,4.667}
      \node[black!60] at (\x,.3) {\footnotesize stopped};
    \foreach \k/\c in {3/first,4/second}{
      \fill[\c!12] (\k-.667,0) rectangle (\k+.333,.6);
      \node[\c] at (\k-.333,.3) {\(C_{\k}\)};
    }
    \draw (0,0) rectangle (6,.6);
    \foreach \k in {1,...,5} \draw (\k,0)--(\k,.6);
    \foreach \k in {1,...,6} \draw[split] (\k-.667,-.14)--(\k-.667,.74);
    \draw[go] (3.5,-.3)--(3.17,-.3) node[midway,below=1pt] {\(m'\)};
  \end{scope}
\end{tikzpicture}
\caption{An illustration of the replay on six paths with
\(P_1\in X\). The common record begins with
\((m,X\text{-cut},\CW)\) followed by
\((m',Y\text{-cut},\CCW)\). When replaying the first message,
\(C_1\) stops because it has no neighbor participating in the
replay at its \(X\)-cut. When replaying the second message,
\(C_2\) stops because \(C_1\) has already stopped, and \(C_5\)
stops at the other end.}
\label{fig:bits-chain}
\end{figure}

It remains to handle the two ends of the chain. If a piece
has no participating neighbor across the cut specified by
the next message, we \emph{stop} that piece by delivering
no further messages to its processes. Its neighbor then
becomes the new end of the chain.

The key observation is that the newly exposed cut is of
the opposite kind. For example, if a piece stops because
it lacks a neighbor across an \(X\)-cut, the newly exposed
cut is a \(Y\)-cut. Thus, the same message cannot cause the
next piece to stop. Each message in the common record can
therefore stop at most one piece at each end of the chain.

After replaying the entire record, each remaining piece
completes its replay by performing the remaining internal
deliveries of its experiment. Since the record contains
fewer than \(t\) bits and every message is nonempty, there
are at most \(t-1\) messages in the record. Hence all but
at most \(t-1\) pieces at each end complete their replay.

Throughout this construction, no message is delivered across
either end of the concatenated path. We have therefore obtained
a prepared path of size \(qs\).

\paragraph{Step 4: Comparing the two orders.}
It remains to show that we can force at least \(qst/16\)
additional bits to be delivered on the merged path.
Recall from Step~1 that if an experiment ends without a leader,
at least \(st/2\) new bits are delivered inside the two pieces
combined. The difficulty is that Step~3 replays only one of
these pieces, and most of the communication could have taken
place inside the other piece.

To account for both pieces, we carry out Step~3 separately
for the following two orders of the paths:
\[
  P_1,P_2,\ldots,P_q
  \qquad\text{and}\qquad
  P_q,P_{q-1},\ldots,P_1.
\]
We reverse only the order of the paths, keeping the clockwise
order of the processes within each path unchanged. Since the
consecutive pairs are the same in both orders, we can use
exactly the same experiments and the same common cut record.

Consider any consecutive pair \(P_k,P_{k+1}\). In the forward
order, the piece between their cuts is \(R(P_k)L(P_{k+1})\).
In the reverse order, it is \(R(P_{k+1})L(P_k)\). These are
precisely the two pieces of the experiment on \(P_k\) and
\(P_{k+1}\). Thus, by considering both orders, we can replay
both pieces of the same experiment.

We need to account for the possibility that some pieces near
the two ends may stop early. By Step~3, this can happen only
among the first and last \(t-1\) pieces in either order.
Hence, for every
\[
  t\le k\le q-t,
\]
both pieces of the experiment on \(P_k\) and \(P_{k+1}\)
complete their replay, one in each order. This gives us
\(q-2t+1\) experiments for which we can reproduce the entire
execution across the two orders.

We claim that at most two of these experiments can have ended
with a leader. Indeed, if a process has decided \leader\ in
one of these experiments, we reproduce its decision in whichever
order contains its piece. If three experiments had ended with
a leader, at least two of these decisions would be reproduced
in the same order. Since the pieces in each order are disjoint,
this would give us two distinct processes deciding \leader\
on a single prepared path, contradicting
Lemma~\ref{lem:bits-consistency}.

Consequently, at least \(q-2t-1\ge q/4\) experiments ended
without a leader, where we used \(q=8t\). In each such
experiment, the two pieces together account for at least
\(st/2\) new bits by Step 1. 
Thus, the total number of additional bits delivered across
the two orders is at least
\[
  \frac q4\cdot\frac{st}{2}=\frac{qst}{8}.
\]
At least one of the two orders therefore gives us a prepared
path of size \(qs\) on which at least \(qst/16\) additional
bits are delivered, as desired.
\end{proof}


\begin{thebibliography}{99}\small
\setlength{\parskip}{0pt}
\setlength{\itemsep}{2pt}
\setlength{\parsep}{0pt}

\bibitem{abrahamson}
K. Abrahamson, A. Adler, R. Gelbart, L. Higham, and D. Kirkpatrick.
\href{https://doi.org/10.1137/0218002}{The bit complexity of randomized
leader election on a ring}.
\emph{SIAM Journal on Computing}, 18(1), pages~12--29, 1989.

\bibitem{angluin}
D. Angluin.
\href{https://doi.org/10.1145/800141.804655}{Local and global properties
in networks of processors (extended abstract)}.
In \emph{STOC}, pages~82--93, 1980.

\bibitem{burns}
J. E. Burns.
A formal model for message passing systems.
Technical Report~91, Computer Science Department, Indiana University,
Bloomington, 1980.

\bibitem{simulation}
K. Censor-Hillel, S. Cohen, R. Gelles, and G. Sela.
\href{https://doi.org/10.1007/s00446-023-00452-2}{Distributed
computations in fully-defective networks}.
\emph{Distributed Computing}, 36(4), pages~501--528, 2023.

\bibitem{networks}
J. Chalopin, Y.-J. Chang, L. Chen, G. A. Di Luna, and H. Zhou.
\href{https://doi.org/10.1007/s00446-026-00517-y}{Non-uniform
content-oblivious leader election in 2-edge-connected networks}.
\emph{Distributed Computing}, 39(3), article~25, 2026.

\bibitem{nonuniform}
J. Chalopin, Y.-J. Chang, L. Chen, G. A. Di Luna, and H. Zhou.
\href{https://doi.org/10.1145/3816782.3819193}{Non-uniform
content-oblivious leader election on oriented asynchronous rings}.
In \emph{SPAA}, pages~490--502, 2026.

\bibitem{counting}
J. Chalopin, Y.-J. Chang, G. A. Di Luna, and H. Zhou.
\href{https://doi.org/10.1145/3796701.3815917}{Efficient counting
and simulation in content-oblivious rings}.
In \emph{PODC}, pages~224--234, 2026.

\bibitem{chang1979}
E. Chang and R. Roberts.
\href{https://doi.org/10.1145/359104.359108}{An improved algorithm for
decentralized extrema-finding in circular configurations of processes}.
\emph{Communications of the ACM}, 22(5), pages~281--283, 1979.

\bibitem{trees}
Y.-J. Chang, L. Chen, and H. Zhou.
\href{https://doi.org/10.4230/LIPIcs.ITCS.2026.36}{Beyond
2-edge-connectivity: Algorithms and impossibility for content-oblivious
leader election}.
In \emph{ITCS}, pages~36:1--36:23, 2026.

\bibitem{cornejo}
A. Cornejo and F. Kuhn.
\href{https://doi.org/10.1007/978-3-642-15763-9_15}{Deploying wireless
networks with beeps}.
In \emph{DISC}, pages~148--162, 2010.

\bibitem{dinitz2008}
Y. Dinitz, S. Moran, and S. Rajsbaum.
\href{https://doi.org/10.1145/1326554.1326557}{Bit complexity of
breaking and achieving symmetry in chains and rings}.
\emph{Journal of the ACM}, 55(1), pages~3:1--3:28, 2008.

\bibitem{dufoulon}
F. Dufoulon, J. Burman, and J. Beauquier.
\href{https://doi.org/10.4230/LIPIcs.DISC.2018.20}{Beeping a
deterministic time-optimal leader election}.
In \emph{DISC}, pages~20:1--20:17, 2018.

\bibitem{forster}
K.-T. F\"orster, J. Seidel, and R. Wattenhofer.
\href{https://doi.org/10.1007/978-3-662-45174-8_15}{Deterministic
leader election in multi-hop beeping networks (extended abstract)}.
In \emph{DISC}, pages~212--226, 2014.

\bibitem{franklin1982}
W. R. Franklin.
\href{https://doi.org/10.1145/358506.358517}{On an improved algorithm
for decentralized extrema finding in circular configurations of processors}.
\emph{Communications of the ACM}, 25(5), pages~336--337, 1982.

\bibitem{eulerian}
F. Frei, R. Gelles, A. Ghazy, and A. Nolin.
\href{https://arxiv.org/abs/2612.04090}{Composable content-oblivious
leader election on Eulerian graphs}.
arXiv:2612.04090, 2026.

\bibitem{rings}
F. Frei, R. Gelles, A. Ghazy, and A. Nolin.
\href{https://doi.org/10.1007/s00446-025-00491-x}{Content-oblivious
leader election on rings}.
\emph{Distributed Computing}, 39(2), article~12, 2026.

\bibitem{hirschberg}
D. S. Hirschberg and J. B. Sinclair.
\href{https://doi.org/10.1145/359024.359029}{Decentralized
extrema-finding in circular configurations of processors}.
\emph{Communications of the ACM}, 23(11), pages~627--628, 1980.

\bibitem{lelann1977}
G. Le Lann.
\href{https://www-roc.inria.fr/novaltis/publications/IFIP\%20Congress\%201977.pdf}{Distributed
systems---towards a formal approach}.
In \emph{IFIP Congress}, pages~155--160, 1977.

\bibitem{pachl}
J. Pachl, E. Korach, and D. Rotem.
\href{https://doi.org/10.1145/1634.1889}{Lower bounds for distributed
maximum-finding algorithms}.
\emph{Journal of the ACM}, 31(4), pages~905--918, 1984.

\bibitem{peterson1982}
G. L. Peterson.
\href{https://doi.org/10.1145/69622.357194}{An \(O(n\log n)\)
unidirectional algorithm for the circular extrema problem}.
\emph{ACM Transactions on Programming Languages and Systems},
4(4), pages~758--762, 1982.

\end{thebibliography}
\end{document}